\documentclass[11pt]{article}

\makeatletter
\RequirePackage{lmodern}
\RequirePackage[letterpaper,
  textwidth=6.6in, top=0.75in, bottom=1in, footskip=30pt]{geometry}

\RequirePackage[round,authoryear]{natbib}
\RequirePackage[font=small, labelfont=bf, labelsep=colon,
  justification=justified, singlelinecheck=true]{caption}
\def\@affiliation{}
\def\@corresponding{}
\newcommand{\affiliation}[1]{\gdef\@affiliation{#1}}
\newcommand{\correspondingauthor}[1]{\gdef\@corresponding{#1}}

\AtBeginDocument{%
  \providecommand{\orcid}[1]{%
    \href{https://orcid.org/#1}{\includegraphics[height=0.8em]{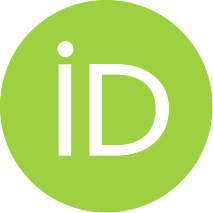}}}}

\renewcommand{\maketitle}{%
  \par
  \begingroup
    \thispagestyle{plain}%
    {\centering
      {\LARGE\@title\par}%
      \vskip 0.8em
      {\large\@author\par}%
      \ifx\@affiliation\@empty\else
        \vskip 0.6em
        {\normalsize\@affiliation\par}%
      \fi
      \ifx\@corresponding\@empty\else
        \vskip 0.8em
        {\normalsize\@corresponding\par}%
      \fi
      \vskip 0.8em
      {\small\itshape
      Accepted version.
      \par}%
    \par}%
    \vskip 1.2em
  \endgroup
  \setcounter{footnote}{0}%
  \global\let\maketitle\relax
  \global\let\thanks\relax
}

\renewenvironment{abstract}{%
  \par\begingroup
  \small
  \setlength{\parindent}{0pt}%
  {\centering\bfseries Abstract\par}%
  \smallskip\noindent\ignorespaces
}{%
  \par\endgroup\medskip
}

\newcommand{\keywords}[1]{%
  \par\begingroup
  \small\noindent\textbf{Keywords:} #1\par
  \endgroup\medskip
}

\def\@seccntformat#1{%
  \@ifundefined{#1@cntformat}%
    {\csname the#1\endcsname\quad}%
    {\csname #1@cntformat\endcsname}}
\g@addto@macro\appendix{%
  \def\section@cntformat{Appendix~\thesection\quad}}

\renewcommand{\section}{%
  \@startsection{section}{1}{\z@}%
    {-3.5ex \@plus -1ex \@minus -0.2ex}%
    {2.0ex \@plus 0.2ex}%
    {\normalfont\Large\bfseries\raggedright}}
\renewcommand{\subsection}{%
  \@startsection{subsection}{2}{\z@}%
    {-3.0ex \@plus -1ex \@minus -0.2ex}%
    {1.5ex \@plus 0.2ex}%
    {\normalfont\large\bfseries\raggedright}}
\renewcommand{\subsubsection}{%
  \@startsection{subsubsection}{3}{\z@}%
    {-2.5ex \@plus -1ex \@minus -0.2ex}%
    {1.2ex \@plus 0.2ex}%
    {\normalfont\normalsize\bfseries\raggedright}}
\renewcommand{\paragraph}{%
  \@startsection{paragraph}{4}{\z@}%
    {1.5ex \@plus 0.5ex \@minus 0.2ex}%
    {-1em}%
    {\normalfont\normalsize\bfseries}}

\AtBeginDocument{%
  \setlength{\bibsep}{6pt plus 2pt}%
  \setlength{\bibhang}{1em}%
  }

\makeatother

\usepackage[utf8]{inputenc}
\usepackage[T1]{fontenc}
\usepackage{xcolor}
\usepackage{amsmath,amssymb,amsfonts}
\usepackage{booktabs}
\usepackage{nicefrac}
\usepackage{microtype}
\usepackage{graphicx}
\usepackage{acronym}
\usepackage{dcolumn}
\usepackage{bm}
\usepackage{subcaption}
\usepackage{siunitx}
\usepackage{comment}
\usepackage{empheq}
\usepackage{makecell}
\usepackage{tikz}

\usepackage[colorlinks,allcolors=blue]{hyperref}
\usepackage{doi}

\usepackage{tikz}
\DeclareRobustCommand{\legendcircle}[1]{\tikz[baseline=-0.5ex]\fill[#1] (0,0) circle (0.65ex);}
\DeclareRobustCommand{\legendline}[1]{\tikz[baseline=0.4ex]\draw[#1,thick] (0,0)--(1.5em,0);}
\definecolor{parula1}{rgb}{0.243,0.149,0.659}
\definecolor{parula2}{rgb}{0.282,0.298,0.937}
\definecolor{parula3}{rgb}{0.204,0.478,0.992}
\definecolor{parula4}{rgb}{0.129,0.639,0.89}
\definecolor{parula5}{rgb}{0.071,0.745,0.725}
\definecolor{parula6}{rgb}{0.361,0.8,0.463}
\definecolor{parula7}{rgb}{0.784,0.757,0.161}
\definecolor{parula8}{rgb}{0.996,0.792,0.2}
\definecolor{parula9}{rgb}{0.976,0.984,0.082}
\definecolor{summer1}{rgb}{0.0000,0.5000,0.4}
\definecolor{summer2}{rgb}{0.2000,0.6000,0.4}
\definecolor{summer3}{rgb}{0.4000,0.7000,0.4}
\definecolor{summer4}{rgb}{0.6000,0.8000,0.4}
\definecolor{summer5}{rgb}{0.8000,0.9000,0.4}
\definecolor{summer6}{rgb}{1.0000,1.0000,0.4}
\definecolor{summer1_8}{rgb}{0.0000,0.5000,0.4}
\definecolor{summer2_8}{rgb}{0.1429,0.5714,0.4}
\definecolor{summer3_8}{rgb}{0.2857,0.6429,0.4}
\definecolor{summer4_8}{rgb}{0.4286,0.7143,0.4}
\definecolor{summer5_8}{rgb}{0.5714,0.7857,0.4}
\definecolor{summer6_8}{rgb}{0.7143,0.8571,0.4}
\definecolor{summer7_8}{rgb}{0.8571,0.9286,0.4}
\definecolor{summer8_8}{rgb}{1.0000,1.0000,0.4}

\newcommand{\Rey}{\mathrm{Re}}

\acrodef{GLOR}{Global Low-Order Reconstruction}
\acrodef{LLOR}{Local Low-Order Reconstruction}
\acrodef{LASSO}{Least Absolute Shrinkage and Selection Operator}
\acrodef{LQG}{Linear Quadratic Gaussian}
\acrodef{MPC}{Model Predictive Control}
\acrodef{ODE}{Ordinary Differential Equation}
\acrodef{SCC}{Strongly Connected Component}
\acrodef{SINDy}{Sparse Identification of Nonlinear Dynamics}
\acrodef{PIV}[PIV]{Particle Image Velocimetry}
\acrodef{CFD}[CFD]{Computational Fluid Dynamics}
\acrodef{POD}[POD]{Proper Orthogonal Decomposition}
\acrodef{LOR}[LOR]{Low-Order Reconstruction}
\acrodef{ROM}[ROM]{Reduced-Order Model}
\acrodef{ROMs}[ROMs]{Reduced-Order Models}
\acrodef{SPOD}[SPOD]{Spectral Proper Orthogonal Decomposition}
\acrodef{DMD}[DMD]{Dynamic Mode Decomposition}
\acrodef{ISOMAP}[ISOMAP]{isometric mapping}
\acrodefplural{ROM}[ROMs]{Reduced-Order Models}
\acrodef{SVD}[SVD]{Singular Value Decomposition}
\acrodef{NTR}[NTR]{non-time-resolved}
\acrodef{PSD}[PSD]{Power Spectral Density}
\acrodef{VQPCA}{Vector Quantization Principal Component Analysis}
\acrodef{TLF}[TLF]{Two-Line Fit}
\acrodef{ST-CNM}[ST-CNM]{Space-Time Cluster-Based Network Model}
\acrodef{CNM}[CNM]{Cluster-based Network Model}
\acrodef{MDS}[MDS]{Multidimensional Scaling}

\title{Divide and conquer complex flows.
\\Part~2: data-driven compound local modelling}

\author{%
  Guy Y. Cornejo Maceda\textsuperscript{1*}\,\orcid{0000-0001-7499-7569},\enspace
  Qihong L. Li-Hu\textsuperscript{1*}\,\orcid{0009-0008-5601-9970},\enspace
  Andrea Ianiro\textsuperscript{1}\,\orcid{0000-0001-7342-4814},\enspace
  Stefano Discetti\textsuperscript{1}\,\orcid{0000-0001-9025-1505}}

\affiliation{%
  \textsuperscript{1}Department of Aerospace Engineering, Universidad Carlos III de Madrid,\\
  Avda. Universidad 30, Leganés, 28911, Madrid, Spain.}

\correspondingauthor{%
  *Corresponding author(s). E-mail(s):
  \href{mailto:gcornejo@ing.uc3m.es}{gcornejo@ing.uc3m.es};
  \href{mailto:qihonglorena.li@uc3m.es}{qihonglorena.li@uc3m.es}}

\hypersetup{
  pdftitle={Divide and conquer complex flows.
\\Part~2: data-driven compound local modelling},
  pdfsubject={physics.flu-dyn},
  pdfauthor={Guy Y. Cornejo Maceda, Qihong L. Li-Hu, Andrea Ianiro, Stefano Discetti},
  pdfkeywords={Clustering, Manifold learning, ROM, POD, PIV},
}

\begin{document}
\maketitle

\begin{abstract}
This work is the second part of a study leveraging the divide-and-conquer philosophy for flow modelling.
Part~1 (Li-Hu \textit{et al.} 2026) addressed the cluster-based description of flow kinematics with a space-time partitioning of the snapshot data.
This second part presents a framework for the systematic construction of compound local and parsimonious reduced-order models.
The methodology includes three key enablers.
First, a local-dynamics-based decomposition of the flow domain into overlapping subdomains (\textit{divide}).
Second, the construction of a network that describes the interaction between subdomains.
Third, a sequential model identification learns the local dynamics and interactions between subdomains (\textit{conquer}).
The framework is validated on three increasingly complex configurations: numerical simulations of the fluidic pinball, three cylinders arranged in an equilateral triangle pointing upstream, at $\Rey=30$ and under periodic forcing, and two-dimensional time-resolved particle image velocimetry data of a transitional jet flow at $\Rey=3300$ and of a turbulent cavity flow at $\Rey = 3.3\times 10^5$.
In all cases, the resulting models are parsimonious, physically interpretable, and capable of reproducing the dominant features of multi-dynamics flows.
The modelling of the forced fluidic pinball suggests that compound local modelling can accommodate non-periodic actuation, opening the way towards control-oriented modelling.

The proposed methodology offers a data-driven approach for building simple, interpretable models for prediction and control.
\end{abstract}


\section{Introduction} \label{sec:Introduction}
Constructing accurate low-dimensional models for the prediction and control of fluid flows is central to a broad range of engineering applications
including
drag reduction,
flow separation,
and jet mixing,
with the objective of
improving aerodynamic efficiency,
reducing fuel consumption,
and mitigating noise,
to name a few examples~\citep{brunton2015closed}.
Despite the rapid evolution of computational capabilities over the last few decades, the modelling and control of complex nonlinear fluid flows remains an open challenge.
In particular, flows exhibiting multiple coexisting dynamical regimes and broad spatio-temporal scales pose greater difficulty due to the large dimensionality of the problem and strong nonlinearities.
Such systems are typically characterised by intricate phase space geometries,
that hinder the derivation of simple global descriptions of the flow.
Consequently, even if \ac{POD} Galerkin models
are relatively straightforward to derive,
the dimensionality of the governing equations renders full-order models computationally prohibitive for real-time flow prediction and control,
motivating the development of \acp{ROM} that retain the dominant and most relevant flow features~\citep{lassila2014model}. 

One key application of \ac{ROM} is the prediction of the flow dynamics for the optimisation of control strategies
such as optimal control or \ac{MPC}.
In particular, \ac{LQG} and $\mathcal{H}_{\infty}$ loop-shaping have been successful in many applications.
\citet{Semeraro2011jfm} delay transition in a boundary layer with a snapshot-based \ac{LQG} controller obtained via balanced truncation.
\citet{Flinois2016jfm} stabilise the wake behind a D-shaped body with robust control based on a model identified from the impulse response output. 
\citet{Alarcon2025jfm} attenuate the streaks formed on a wing with an input-output-based \ac{LQG} control.
\ac{MPC} has demonstrated promising performance in nonlinear flow control applications requiring the estimation of the flow dynamics within a prediction window at each control step.
For example, \citet{Bewley2001jfm} employ a DNS-based predictive control to relaminarise a channel flow with a 50\% drag reduction.
To overcome the computational load of \ac{MPC} associated with the systematic flow prediction, sensor-based methods have been explored:
\citet{Bieker2020tcfd} learn a predictive control model with a recurrent neural network and use sensor information as input;
\citet{Sasaki2020e} learn computationally efficient control laws based on optimally controlled flow data obtained via \ac{MPC} for cylinder flow stabilisation;
\citet{marra2024self} identify a model of the aerodynamic forces for the fluidic pinball using \ac{SINDy}~\citep{brunton2016discovering,brunton2016sparse}.
Despite these advances, the effectiveness of model-based control critically depends on the availability of sufficiently accurate and computationally efficient reduced-order models capable of predicting the system dynamics.
This work proposes improving model accuracy and computational efficiency by focusing on local regions with definite dynamics.

Model-based techniques aim to approximate the underlying governing equations through reduced-order representations of the flow dynamics, thus inferring low-dimensional operators from simulation or experimental data.
A major class of reduced-order models is projection-based models, which are well-established and have roots in works such as \cite{lumley1981coherent, sirovich1987turbulence, holmes2012turbulence}.
Traditionally, projection-based models are based on the projection of the dynamics equations onto the reduced \ac{POD} basis.
These are intrusive methods, requiring access to the dynamical equations~\citep{rempfer1994dynamics,holmes1997low, ravindran2000reduced, rowley2004model,noack2011galerkin,balajewicz2013low,rowley2017model}.
These methods were shown to be effective in capturing the dynamics of the coherent structures.
Another branch of this type of model, the so-called data-driven approach, is based on non-intrusive methods that learn the reduced models directly from data by inferring the operator without explicit access to the governing equations.
Representative examples are \ac{DMD} and its variants that have been employed to identify coherent spatio-temporal structures in fluid flows~\citep{schmid2010dynamic,rowley2009spectral,williams2015data}. \ac{DMD}-based methods are particularly effective for approximating linear, oscillatory, and transient dynamics through linear representations of the underlying evolution operator. However, their reliance on global linear approximations strongly limits their ability to capture dynamics that vary significantly across the state space or exhibit strong nonlinearities. Extended and kernel-based formulations partially alleviate these limitations, albeit often at the expense of interpretability and increased modelling complexity.
Sparse identification methods such as SINDy~\citep{brunton2016discovering,brunton2016sparse,loiseau2018sparse}, or operator inference~\citep{peherstorfer2016data,
benner2020operator,kramer2024learning} propose alternatives for more accurate models by incorporating nonlinear terms into their structure.
These approaches are particularly attractive for experimental measurements or when high-fidelity solvers are not available.

Nonetheless, these regression models are inherently global, i.e., built on a single set of latent coordinates to represent the flow across all the different dynamical regimes.
Thus, flows with regime transitions, multi-stability, or strongly nonlinear attractor geometries often require a large number of modes or high-order terms to achieve accurate modelling. This creates an inherent trade-off between model fidelity and parsimony, particularly in systems where the underlying dynamics are locally simple but globally complex. 

Recent developments in multiscale and nonlinear decomposition techniques have further advanced reduced-order modelling of nonlinear flows.
For instance, \citet{callaham2023multiscale} introduced a multiscale closure framework to account for interactions between resolved and unresolved scales in reduced-order models. By incorporating the influence of truncated dynamics, this approach has demonstrated improved stability and predictive capability in complex flow configurations, including lid-driven cavity flows and vortex pairing in mixing layers.
Related manifold-based approaches have also been proposed to exploit nonlinear correlations among modal coefficients and identify low-dimensional structures underlying the flow dynamics~\citep{callaham2022role}.
While such methods improve model compactness and can enhance long-term stability, their applicability may remain limited for strongly chaotic or fully turbulent flows, where the underlying dynamics are often distributed across multiple interacting scales and may not admit a simple low-dimensional representation.

In this context, an alternative perspective, based on the \textit{divide-and-conquer} paradigm~\citep{LiHuQ2026manuscript}, is that, although global flow dynamics may be highly nonlinear, the dynamics within localised regions of state space may admit comparatively simple low-order descriptions, while transitions between regions collectively encode the global nonlinear behaviour.
The flow is no longer described globally but with a compound of local interacting models.
\citet{LiHuQ2026manuscript} gives a detailed description of past work related to this idea.
Here,
we simply refer to notable works that partition the flow in the phase space~\citep{parente2009identification,amsallem2012nonlinear,Deng2025ams,colanera2025quantized},
sequence of snapshots~\citep{Kaiser2014jfm, LiH2021jfm,Fernex2021sa,geelen2022localized} or in the spatial domain~\citep{XiaoD2019cf,Munoz2023pof},\citep{cuadrado2026manifold}, including zonal \ac{POD}-Galerkin models with prescribed zones \citep{Bergmann2018jcp} and partial \ac{POD} \citep{Xu2025pof}.
Closest to the present work, \citet{Deng2025ams} proposed clusterwise modelling, in which the partitioning is performed in the phase space, and each local model is valid in a region of the state space visited sequentially in time. Here, in contrast, the partitioning is performed in the physical space, and the local models coexist and interact at every instant. Domain-decomposed data-driven models have been proposed for large-scale systems \citep{Farcas2024aiaaj} and for dynamics with spatially localised features \citep{Gkimisis2025cmame}.


The present work builds on these advances and on the \textit{divide-and-conquer} paradigm to propose a diptych on data-driven modelling.
In the first part~\citep{LiHuQ2026manuscript},
we propose a spatial and temporal partitioning to characterise the kinematics of the flow.
In the present work (Part 2), the divide-and-conquer philosophy is leveraged to build a data-driven predictive model that includes actuation.

\begin{figure}[t!]
    \centering
    \includegraphics[scale = 1]{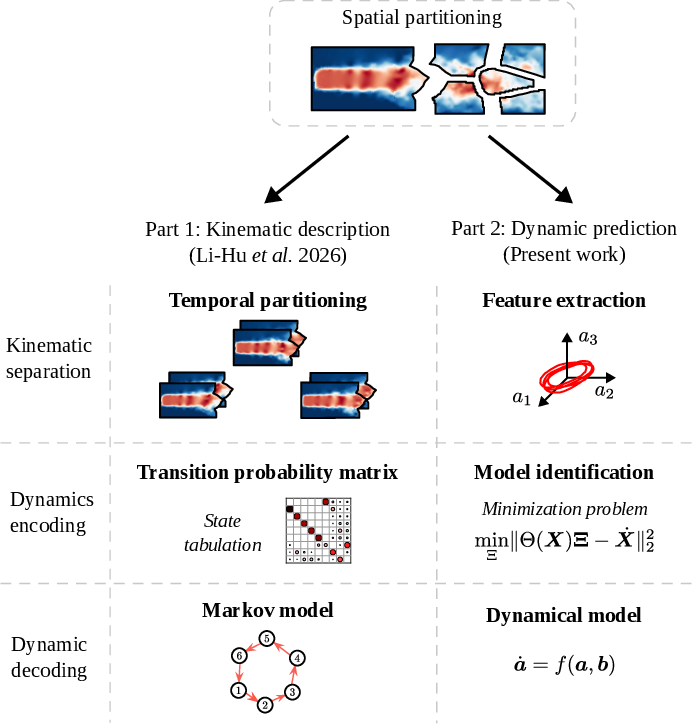}
    \caption{Schematic of the divide-and-conquer framework.
    Part 1 (left) gives a description of the kinematics of the flow, while Part 2 (right) identifies a dynamical model including forcing.
    }
    \label{Fig:TwoPartDisambiguation}
\end{figure}

The core of the divide-and-conquer method that brings these two parts together is the automatic spatial partitioning.
This approach comes in two methods (see figure~\ref{Fig:TwoPartDisambiguation}).
Part 1 \citep{LiHuQ2026manuscript} proposes a \emph{descriptive} model of the flow.
The local Markov models characterise the flow for a global depiction of the dynamics.
The dynamics are described with the transition probability matrix that encodes the statistical transition between representative flow states.
This framework allows for a prediction in time for stationary flows,
but is not adapted for arbitrary forcing.
Indeed, spatially augmented Markov models, where the transition probability of each subdomain depends on the state of neighbouring subdomains and on forcing, can propagate the effect of forcing.
However, this approach is hampered by the combinatorial explosion of conditioned probabilities and the discretisation of a continuous forcing.
%
%
In contrast, the present work (Part 2) identifies a novel compound representation of the flow.
This representation naturally includes forcing in the structure of the model,
i.e., there is a closed-form expression that relates the time derivative of the flow state to the actuation command.
This is achieved by solving a regression problem.
The effect of the control is then propagated across the domain by coupling the local dynamical systems.
This framework allows for a global prediction of the flow for an arbitrary forcing
with local simple models that aid the understanding of the actuation mechanism or the interaction between the different flow structures.
This study demonstrates the viability of compound modelling for complex flows.

We validate the proposed framework using two benchmark configurations previously introduced in \citet{LiHuQ2026manuscript}, and a third additional one, an experimental turbulent compressible cavity flow.

The first two cases are low Reynolds number flows that capture key features of more complex flows,
namely forcing and localised dynamics.

The first is the forced fluidic pinball~\citep{deng2020jfm,cornejo2021stabilization}.
The system consists of three identical cylinders arranged in an equilateral triangular configuration, which exhibits a rich bifurcation sequence and multiple wake symmetry states as the Reynolds number increases. Cylinder rotation is additionally incorporated as a control input, demonstrating the ability of the framework to accommodate actuation, as a step towards model-based flow control. The second case considers a transitional turbulent jet characterised using two-dimensional \ac{PIV} measurements, thereby assessing the robustness of the methodology under experimental noise and the increased complexity of transitional free shear flows. While we employ planar-field datasets, none of the steps of the methodology are specific to two-dimensional data: the spatial manifold is built from the time histories at each grid point, which may include the three velocity components in three-dimensional domains, and the local \ac{POD} and the regression are agnostic to the dimension of the data. The limiting factor is the availability of time-resolved volumetric data. Note that the experimental jet test case is a three-dimensional flow observed in a plane, so that the out-of-plane transport acts as unmodelled dynamics, which is a more demanding configuration than a genuinely two-dimensional flow.
The third case is the turbulent cavity flow of \citet{Zhang2020ef} at $\Rey = 3.3\times10^5$ and $\mathrm{Ma}=0.6$, measured with time-resolved \ac{PIV}, which combines broadband turbulence and resonant Rossiter modes \citep{Schmidt2026communitychallenge}.
It assesses the method on a flow whose dominant mechanism, the acoustic feedback, is not advection-dominated. For this test case, the high rank of the flow, due to the high Reynolds number, poses a significant challenge to the development of a stable reduced-order model~\cite{Ahmed2021pof}.

The remainder of this paper is organised as follows. \S\ref{Sec:Methodology} presents the flow-partitioning and local-modelling methodology. 
Results for the fluidic pinball, including the controlled case, are discussed in \S\ref{Sec:FluidicPinball}, followed by results for the turbulent jet in \S\ref{Sec:Jet}, and for the turbulent cavity flow in \S\ref{Sec:TurbulentCavityFlow}. Finally, conclusions and future perspectives are presented in \S\ref{Sec:Conclusions}.

\section{Methodology}\label{Sec:Methodology}
This section describes the spatial manifold-based compound modelling methodology.
The idea is to derive simple, interpretable local models that interact with one another to model the global dynamics of the system.

\subsection{Overview}
\begin{figure}[t!]
    \centering
    \includegraphics[width=\linewidth]{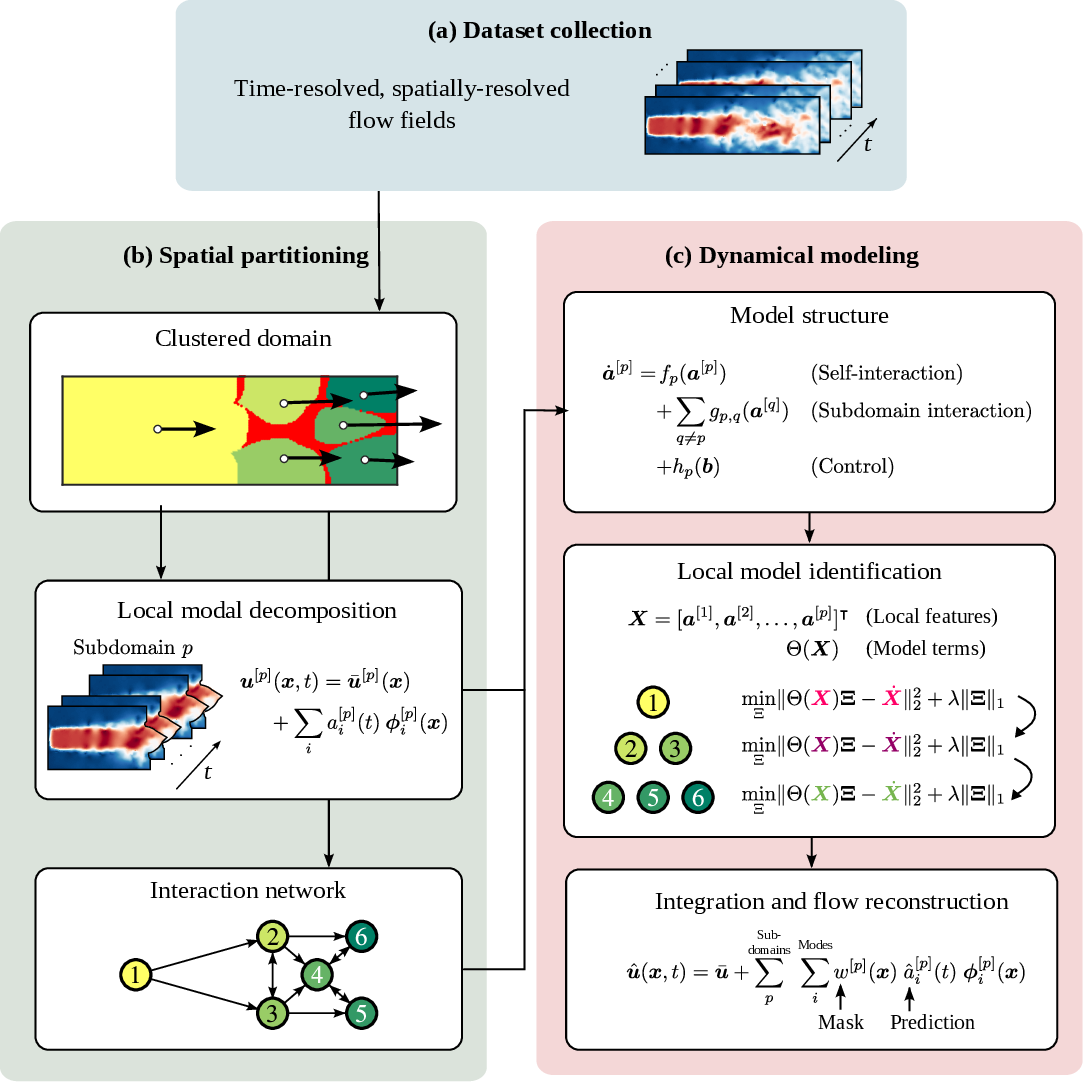}
    \caption{
    Schematic of the spatial compound local modelling methodology.
    The starting point is time-resolved snapshots (a).
    First, the flow is partitioned into subdomains based on the similarity of the local dynamics (b).
    Second, an interaction network between the subdomains and local dynamical models is identified (c).
    The framework allows direct embedding of control into the model.
    }
    \label{Fig:Methodology}
\end{figure}

Figure~\ref{Fig:Methodology} summarises the modelling steps.
First, the flow field is partitioned into different subdomains that are dynamically coherent as described in the first part of this work \citep{LiHuQ2026manuscript}.
The dynamics of a subdomain may be affected by the dynamics of its neighbours.
In particular, this is the case for regions of interaction between coherent structures,
such as vortex pairing, impacting jets,
or regions affected by actuators.
Thus, a faithful model of global dynamics based on local models requires an interaction between the subdomains.
This interaction can be performed in several ways, for example, relating regions with similar dynamics or connecting adjacent subdomains, to name a few.
Following the approach introduced in \cite{LiHuQ2026manuscript}, we use dynamical proximity as the criterion for identifying spatial clusters.
Departing from \citet{LiHuQ2026manuscript}, where non-overlapping subdomains were considered, we allow the subdomains obtained by the spatial clustering process to overlap.
This is motivated by two reasons.
First, overlapping subdomains help smooth out transitions of the coherent structures from one subdomain to the next.
Second, the overlap gives a dynamics-based prior on the interaction between the subdomains.
Cluster overlap is achieved by activating the fuzziness parameter in the fuzzy $k$-means algorithm. 
This overlap is represented in red in figure~\ref{Fig:Methodology}.

Once the flow field is divided into subdomains,
local dynamical features are extracted to describe the local flow dynamics.
In this study, the local features correspond to the temporal coefficients ($a_i^{[p]}$) of a \ac{POD}
applied to the velocity fluctuations in each subdomain.
\ac{POD} also gives local spatial modes, noted $\phi_i^{[p]}$.
Then, interactions between subdomains are established based on their spatial distribution and the direction of advection.
The relationship between subdomains is summarised in the interaction network.
Note that in this work, for all test cases, the partitioning is based on the vorticity time series of each point, while the local feature extraction is carried out with \ac{POD} on the velocity fluctuations.

The global dynamics of the flow are modelled locally.
Each subdomain is modelled by an \ac{ODE}
describing the time evolution of its associated dynamical features ($a_i^{[p]}$).
The right-hand side of the \ac{ODE} includes
three groups of terms.
The first group, referred to as \textit{self-interaction}, describes interactions among subdomain features exclusively.
The second group, named \textit{subdomain interaction}, accounts for the effect of the other subdomains.
The third group encodes the effect of control on the subdomain.
This combined structure allows for separating the complexity of each group of terms.
In this study, the relationship between the time derivatives and dynamical features is modelled via constant-linear-quadratic equations.
The model coefficients are identified with \ac{SINDy}.
The identification of the coefficients is carried out sequentially,
starting from the subdomains that are not dependent on any other, which are typically the 
most energetic subdomains or the ones under the influence of control.
This procedure allows for fine-tuning of the sparsity of each submodel with the number of terms in the regression.
The compound model is then integrated from an initial condition,
and the flow is reconstructed by summing the mean flow
with the product of the predicted flow features and the local spatial modes.
A mask, accounting for the overlap between subdomains, is employed to weight the reconstruction of the fluctuations at the transition regions.
Note also that the dynamical model may be built from dynamical features obtained with other linear \citep{rowley2009spectral,schmid2010dynamic} or nonlinear methods \citep{farzamnik2023snapshots,Solera2024nc,Wang2026cja}.
\ac{POD} is employed here as an exemplifying method with a straightforward extraction of dynamical features and flow field reconstruction.
Key innovations of this work involve coupling of the local models from overlapping subdomains and sequential identification of the compound model coefficients. 

\subsection{Subdomain identification
}\label{Sec:FuzzykMeans}
This subsection briefly describes the methodology used to perform the spatial partitioning of the flow fields into dynamically coherent clusters, hereafter referred to as \textit{subdomains} and denoted $\mathcal{D}_k$.
Their number is noted $N_{\mathcal{D}}$.
For further details, the reader is referred to Part~1 of this work~\citep{LiHuQ2026manuscript}.

The starting point is a dataset composed of $N_t$ time-resolved velocity fields ${\bm{u}(\bm{x},t_k)_{1\leq k \leq N_t}}$, discretised on a spatial grid $\bm{x}_i = (x_i,y_i) \in \mathcal{D} \subset \mathbb{R}^2$ with $N_s$ points,
where $\mathcal{D}$ is the flow domain.
The objective of the partitioning procedure is to 
identify spatial subdomains that exhibit similar kinematic behaviour, thereby forming kinematically distinct regions. To this end, a clustering method is employed to partition the flow field based on its kinematics. 
The clustering is performed in the reduced space obtained through \ac{ISOMAP}~\citep{tenenbaum2000global} applied to the corresponding vorticity fields, as it incorporates information from both the streamwise and transverse velocity components~\citep{LiHuQ2026manuscript}.
This approach maps the spatial points into a reduced manifold in which proximity between points is determined by the similarity of the temporal evolution of vorticity at each location. In this way, the so-called \textit{spatial manifold} is obtained, embedding all the spatial points according to their kinematic similarity. 

It is worth noting that the proposed framework is not restricted to vorticity and can be applied to other flow variables. Different choices of clustering variable may lead to different spatial partitions, as the identified regions are determined by the similarities in the temporal evolution of the selected variable. Consequently, the choice of variable may influence the physical interpretation of the resulting subdomains and their associated network interactions. Nevertheless, the underlying model identification and reconstruction procedures remain applicable regardless of the variable selected for clustering. Therefore, the choice of clustering variable should be guided by the physical phenomena of interest and the desired interpretability of the resulting subdomains.
The identification of subdomains is performed using a fuzzy $k$-means$++$ method \citep{Dunn1973joc,Arthur2007kmeans,Bezdek2012springer}, which combines fuzzy set theory with $k$-means$++$ clustering to identify regions with similar kinematics. The main advantage of this approach is its ability to generate subdomains with soft boundaries, allowing overlap between neighbouring clusters in regions where the kinematics are mixed or shared. This clustering strategy is based on a statistical framework that accounts for measurement uncertainties by assigning each point a degree of membership to the corresponding clusters, with values ranging from $0$ to $1$,  rather than a fixed belonging to a unique cluster. The cluster centroids, $\bm{c}_k$, are computed as the weighted mean of all points, where each point is weighted according to its degree of membership to cluster $C_k$.
The following equations use $\bm{x}$ to denote the generalised coordinates of a spatial point.
In the following, $\bm{x}$ corresponds to the ISOMAP coordinates.


\begin{equation}
\bm{c}_k =
\cfrac{
    \iint_{\mathcal{D}} w_k (\bm{x})^m\; \bm{x} \; \textrm{d} \bm{x}
}
{
    \iint_{\mathcal{D}} w_k (\bm{x})^m \; \textrm{d} \bm{x}
},
\end{equation}

\noindent where $m>1$ is the overlap parameter, which can be tuned to control the level of fuzziness or overlap between neighbouring clusters. Larger values of $m$ produce greater overlap and softer cluster boundaries, whereas smaller values yield harder clustering boundaries with less overlap. The degree of membership is computed as:
\begin{equation}
    w_k (\bm{x}) = \frac{1}
    {
    \sum_{i=1}^{N_{\mathcal{D}}}
    \left(
    \frac{d(\bm{c}_k,\bm{x})}
         {d(\bm{c}_i,\bm{x})}
    \right)^{2/(m-1)}
    }.
\end{equation}

In addition to the fuzzy parameter $m$, a threshold, $\mu$, is introduced to determine cluster membership.

Following Part~1 \citep{LiHuQ2026manuscript}, if the largest membership of a point exceeds the threshold ($\underset{k}{\max} \; w_k(\bm{x}) > \mu$), the point is fully assigned to the corresponding subdomain: its membership is set to one and the memberships to all other clusters are set to zero. Otherwise, the memberships are summed in decreasing order until their cumulative sum exceeds $\mu$; the selected memberships are then normalised to sum to one, the remaining ones are set to zero, and the point is shared among the selected subdomains. By construction, $\sum_k w_k(\bm{x}) = 1$ at every point of the domain.
 
Finally, the clustering algorithm seeks to optimise the weights $\mathcal{W}=[w_1,\dots,w_{N_{\mathcal{D}}}]$ and centroids
$\mathcal{C}=[\bm{c}_1, \dots,\bm{c}_{N_{\mathcal{D}}}]$ that minimise the weighted objective function:


\begin{equation}
    \mathcal{J}(\mathcal{W},\mathcal{C}) =
    \sum_{k=1}^{N_{\mathcal{D}}}
    \iint_{\mathcal{D}}
        w_{k}(\bm{x})^m\;\|\bm{x} - \bm{c}_k\|^2 \; \textrm{d} \bm{x}.
\end{equation}


In this work, the fuzzy parameter and the threshold are set to $m =2$ and $\mu = 0.4$, respectively. These values were selected based on an overlap criterion, yielding a total overlap ratio of approximately $10\%$ between clusters in all cases (i.e., the proportion of points shared between neighbouring subdomains).
For all cases, the fuzzy $k$-means algorithm is initialised with the output of a $k$-means++ clustering.
The algorithm performs 100 runs and 100 iterations for each run.
The output of the fuzzy $k$-means is the clustering that achieves the lowest $\mathcal{J}$.

\subsection{Interaction network}\label{Sec:InteractionNetwork}
The interaction network describes the relationship between clusters.
It is defined as a directed graph where the vertices are the subdomains
and the directed edges indicate the influence of a subdomain on another.
Specifically, an edge pointing from subdomain $\mathcal{D}_1$ to subdomain $\mathcal{D}_2$ indicates that the dynamics of subdomain $\mathcal{D}_1$ influence those of subdomain $\mathcal{D}_2$.
This influence may be understood as a coherent structure transition from one subdomain to the other,
a volume force from an actuator,
or a change in boundary conditions for wall-bounded flows.

We define the influence of the subdomains based on their relative spatial distribution and the advection direction.
Thus, this method is mainly designed for advection-dominated flows, although the applicability is not restricted to them, as demonstrated in \S~\ref{Sec:TurbulentCavityFlow} with the modelling of a cavity flow.
Generalisation to more complex flows is out of scope for this paper.
Note that the criterion may become less reliable where the subdomain-average velocity is small, such as near stagnation or recirculation regions.

Two further limitations are worth noting. First, the criterion is instantaneous, whereas the mechanism of advection of coherent structures is inherently delayed, i.e., a structure leaving a domain will affect the downstream one after a certain transit time. For the statistically stationary cases considered here, this delay is absorbed into the phase of the coupled modes. Non-stationary cases could be considered by explicitly including time-delayed coupling terms. Second, the edges are defined geometrically rather than inferred from the data. A generalised discovery mechanism for the couplings through time-lagged correlations or causal inference tools is left for future work. The network construct itself connects to a broader literature on network-theoretic descriptions of fluid flows \citep{taira2016network}.

It is worth stressing that the network acts as a prior on the structure of the model and not as a constraint on the dynamics within each subdomain: the sparse regression may prune the edges of the network (dashed arrows in figure~\ref{Fig:PinballConfiguration}(c)), but it cannot add couplings that are absent from it. Upstream influences, such as pressure or acoustic feedback, are therefore not represented at this stage. The consequences of this restriction are examined in \S~\ref{Sec:TurbulentCavityFlow} on a flow in which such a mechanism is present.

The limits of the criterion are illustrated for subdomain $\mathcal{D}_{9}$ in \S~\ref{Sec:FluidicPinball}.
First, we compute the mean velocity vector $\bm{v}_{p}$ of each subdomain and assign it to the spatial centroid $\bm{x}_p$ of it.
Note that $\bm{v}_{p}$ is a time-averaged and spatially averaged velocity vector.
The spatial average is computed over subdomain $\mathcal{D}_p$ only.
A subdomain $q$ is said to affect subdomain $p$ if
\begin{enumerate}
    \item[(1)] ~ they share an overlapping region;
    \item[(2)] ~
    their common overlapping region lies, at least partially, in the downstream half-space of subdomain $\mathcal{D}_q$, i.e., the half-space $\{\bm{x} | (\bm{x}-\bm{x}_q)\cdot\bm{v}_q > 0\}$.  
\end{enumerate}
This procedure allows us to simplify the interaction network and thus the resulting model.
Note that the interaction between clusters depends solely on the distribution of the subdomains and the advection velocity.
The current definition of interaction does not include information about the internal dynamics of each subdomain.

\subsection{Compound local model for global dynamics}
The general form of the flow dynamics is:
\begin{equation}
    \dot{\bm{a}}=f(\bm{a})
\end{equation}
where $\bm{a}$ is the dynamical feature vector and $f$ describes the dynamics.
The proposed compound local model is a coupled dynamical system that describes the time evolution of each subdomain.
The dynamics of each subdomain are described by the temporal coefficient of a \ac{POD}.
The \ac{POD} of the fluctuating part of the velocity field is applied to each subdomain, leading to:
\begin{equation}
    \bm{u}^{[p]}(\bm{x},t) = \bar{\bm{u}}^{[p]}(\bm{x}) +
    \sum_{i=1}^{N_m(p)}
        a_i^{[p]}(t)\>
        \bm{\phi}_i^{[p]}(\bm{x})
\end{equation}
where $a_i^{[p]}$ are the temporal coefficients associated with the $i$-th local spatial mode $\bm{\phi}_i^{[p]}$ of the subdomain $p$.
$\bar{\bm{u}}^{[p]}$ is the mean field restricted to subdomain $\mathcal{D}_p$.
In the following, the superscript $[p]$ designates local quantities associated with subdomain $\mathcal{D}_p$.
The absence of a superscript means that the quantities are global.
$N_m(p)$ designates the number of \ac{POD} modes for each subdomain.
Several methods exist to select the number of modes for each subdomain.
In this study, we focus on a \textit{global} approach where all local modes are pooled together and ranked based on their energy content to reduce the number of modes in some subdomains and thus improve interpretability.
Appendix~\ref{App:JetModeSelection} gives more details on the selection method and compares it with a local approach.

\subsection{Compound model structure}
The model consists of a coupled system of equations with three main terms, as shown in Equation~\eqref{Eq:ModelStructure}:
\begin{equation}
\begin{array}{cclr}
    \dot{\bm{a}}^{[p]} &=& f_p(\bm{a}^{[p]}) & \quad \textrm{(Self-interaction)}
    \\ & & + \sum_{q \neq p} g_{p,q}(\bm{a}^{[q]})  & \quad \textrm{(Subdomain interaction)}
    \\ & & + h_p(\bm{b})    & \quad \textrm{(Control)}
\end{array}
\label{Eq:ModelStructure}
\end{equation}
The first term, $f_p$, describes the intrinsic dynamics of subdomain $\mathcal{D}_p$, i.e.,
the self-interaction between
$\dot{\bm{a}}^{[p]}$
and
$\bm{a}^{[p]}$.
The second term accounts for the influence of neighbouring subdomains on the dynamics of subdomain $\mathcal{D}_p$,
and relies on the interaction network introduced above.
The third term accounts for the effect of control,
through the relationship between the actuation command and the temporal modes of the subdomains that are directly affected by the actuator.
The subdomains under the effect of control are identified by verifying whether the subdomain and the actuator share common points:
for moving bodies, the relevant points are those on the boundary,
while volume forces correspond to the locations where the forcing is applied.
For cropped domains, where the actuator is not present, such as those obtained with imaging techniques in experiments,
or for global forcing of the flow,
the control may be connected to all domains a priori. 
A key feature of this framework is its flexibility: it accommodates models of arbitrary complexity in each subdomain independently.
In this work, we adopt a constant-linear-quadratic model for each subdomain.

Note that the functions $f_p$, $g_{p,q}$ and $h_p$ in equation~\eqref{Eq:ModelStructure} are not prescribed by the framework and may belong to any function class.
The constant-linear-quadratic class adopted here is the structure inherited by the Galerkin projection of the Navier--Stokes equations onto a \ac{POD} basis \citep{noack2011galerkin,Loiseau2018jfm}.
It is therefore the natural choice for velocity-based features, and the simplest one that allows a direct physical reading of the coefficients.

Thus, for a given polynomial order, the compound model is formally  equivalent to a global model of the same order but expressed in local coordinates. The partitioning and interaction network (see \S~\ref{Sec:Jet}) impose geometrical constraints that induce sparsity in the model coefficients while preserving the same functional form of the dynamics.

\subsection{Model identification}
Once the structure of the model is chosen, the local models are identified.
In this study, the chosen model is constant-linear-quadratic,
thus, the time derivative of the features is linearly related to the linear and quadratic terms.
We assume that the local dynamics are simpler than the global dynamics.
Thus, the coefficients of the model are sparse.
The coefficients are identified within the \ac{SINDy} framework.
A dictionary of terms is generated based on physics,
then a least-squares regression is employed with an L-1 penalisation that promotes zero coefficients.
In this context, the dictionary consists of linear and quadratic monomials in the \ac{POD} time coefficients and the actuation command.
The regression problem is formulated following the minimisation problem of  \citet{Loiseau2018jfm}:
\begin{subequations}
  \begin{empheq}[left=\empheqlbrace]{align}
    \underset{\bm{\Xi}}{\min} \| \Theta(\bm{X},\bm{b}) \bm{\Xi} - \dot{\bm{X}}\|^2_2 + \lambda \|\bm{\Xi}\|_1\label{Subeq:Regression}\\
    \textrm{s.t.} \; C\bm{\xi} = \bm{d}.\label{Subeq:RegressionConstraint}
  \end{empheq}
  \label{Eq:Regression}
\end{subequations}

\noindent where 
\begin{equation}
    \bm{X} = [\bm{a}^{[1]},\bm{a}^{[2]},\ldots]^{\intercal}
\end{equation}
is a bookkeeping vector that contains the feature vectors of one or several subdomains.
$\Theta(\bm{X},\bm{b})$ is the dictionary of terms of the model,
$\bm{\Xi}$ is the matrix of coefficients to identify,
$\bm{\xi}=\rm{vec}(\bm{\Xi})$ is the flattened matrix $\bm{\Xi}$ into a column vector,
and $C$ and $\bm{d}$ define the linear constraints.
The derivative of the feature vectors, $\dot{\bm{X}}$, is computed using the first-order forward- and backwards-difference schemes for the boundary points and the second-order central-difference scheme for the interior points.
In the following, matrix coefficients and model parameters are used interchangeably.
This framework allows for the inclusion of constraints (equation~\eqref{Subeq:RegressionConstraint}), such as energy preservation~\citep{Loiseau2018jfm}. In the present study, these constraints are imposed to enforce independence between subdomains, retaining only the interactions permitted by the proposed advection-direction criteria.
For this, we simply remove the corresponding terms of the dictionary when performing the regression.
A key parameter for model identification is the sparsity parameter $\lambda$, which tunes the penalisation of the number of coefficients.
The proposed partitioned methodologies allow fine-tuning of $\lambda$ for each subdomain, thus ensuring locally sparse models.
In practice, equation~\eqref{Eq:Regression} is solved with the \texttt{lasso} function of MATLAB.

Before the regression,
the vector $\bm{X}$ and the dictionary are normalised in two different ways.
First, each element of vector $\bm{X}$ is normalised with its standard deviation.
This has two benefits: it ensures that each term of $\dot{\bm{X}}$ has the same absolute noise level, thereby improving derivative estimation;
and it improves the numerical conditioning of the dictionary by preventing loss of floating-point precision during exponentiation.
Second, the dictionary is normalised column-wise by the $L^2$-norm.
This is done to ensure a fair sparsification of the coefficients, preventing the discarding of terms with small amplitudes.
$\bm{X}$ is renormalised after the numerical integration.

\subsection{Training procedure}
The combined optimisation of all $\lambda$ parameters leads to a high-dimensional parameter optimisation problem.
Here, we propose a greedy procedure that optimises the sparsity coefficient of each subdomain sequentially, following the subdomain dependencies.
The idea is to first identify the coefficients of the subdomains that are independent, i.e., those that are not influenced by any other subdomain.
Typically, these subdomains are those related to the incoming flow and those that include control.
Once the coefficients of these subdomains are identified,
they are fixed and employed to identify the coefficients of the subdomains depending on the first subdomain.

However, there may be subdomains that are mutually dependent, e.g.,
subdomain $\mathcal{D}_p$ influences subdomain $\mathcal{D}_q$ and subdomain $\mathcal{D}_q$ influences subdomain $\mathcal{D}_p$.
In this case, the coefficients of these subdomains need to be derived simultaneously as the dynamics of $\bm{a}^{[p]}$ and $\bm{a}^{[q]}$ are coupled.

In practice, the \acp{SCC} of the interaction network are first identified.
\acp{SCC} are subnetworks where any vertex can be reached from any other vertex with a directed path, and no other vertex can be added to the network without losing the first property.
\acp{SCC} are identified with Tarjan's algorithm~\citep{Tarjan1972siam}.
Then, the coefficient of each \ac{SCC} is identified following the procedure described above.

\subsection{Flow field reconstruction}
Once the coefficients are identified, the model is integrated from an initial condition.
The initial condition is obtained by projecting one snapshot onto the local spatial \ac{POD} modes ($\bm{\phi}^{[p]}_i$).
The ODE solver is the \texttt{ode45} function of MATLAB.
The solver is an explicit Runge-Kutta formula with variable step size.
The absolute and relative tolerances are set to $10^{-10}$.
The predicted flow field, $\hat{\bm{u}}$, is reconstructed as:
\begin{equation}
    \hat{\bm{u}}(\bm{x},t) = \bar{\bm{u}} +
                        \sum_{p=1}^{N_{\mathcal{D}}}
                        \sum_{i=1}^{N_m(p)}
                        w^{[p]}(\bm{x})
                        \;\hat{a}_i^{[p]}(t)
                        \; \bm{\phi}^{[p]}_i(\bm{x})
\end{equation}
where $\hat{a}$ is the predicted time coefficients and $w^{[p]}$ are the overlapping weights of subdomain $\mathcal{D}_p$ defined in \S~\ref{Sec:FuzzykMeans}.
The sparsity coefficient $\lambda$ is optimised to minimise the reconstruction error:
\begin{equation}
    \mathcal{E} =
    \cfrac{\| {\bm{U}} - \hat{\bm{U}} \|_2}
    {\| \bm{U} \|_2}
    \label{eq:eqblending}
\end{equation}
where $\bm{U}$ and $\hat{\bm{U}}$ are the snapshot matrices of the original and reconstructed fluctuation data, respectively.

Note that the local POD bases of neighbouring subdomains are not mutually orthogonal in these regions; the initial condition is obtained by projecting the snapshot onto each local basis independently, and the blending equation resolves the resulting redundancy. This potentially generates discontinuities at the edges due to non-conformity of the basis and differing energy resolved per subdomain, as it will be discussed in the following sections. 

While it goes beyond the scope of this work, following the Whitney embedding theorem \citep{whitney1944self}, a low-dimensional manifold can be represented with a reduced set of coordinates. Therefore, the availability of a model with a reduced set of coefficients might be exploited for sparse sensor placement. Recent examples of coefficient estimation, leading to full field estimation, with a limited number of sensors include, e.g. \cite{marra2024actuation} and \cite{fukami2025compact}.

\section{Modelling of the fluidic pinball under stationary control}
\label{Sec:FluidicPinball}

In this section, we demonstrate the capabilities of the compound local modelling for a flow under control actions.
The test case is the fluidic pinball under periodic forcing as described by \citet{LiHuQ2026manuscript}.

\subsection{Data set}
\begin{figure}[t!]
    \centering
    \includegraphics[width = 0.9\textwidth]{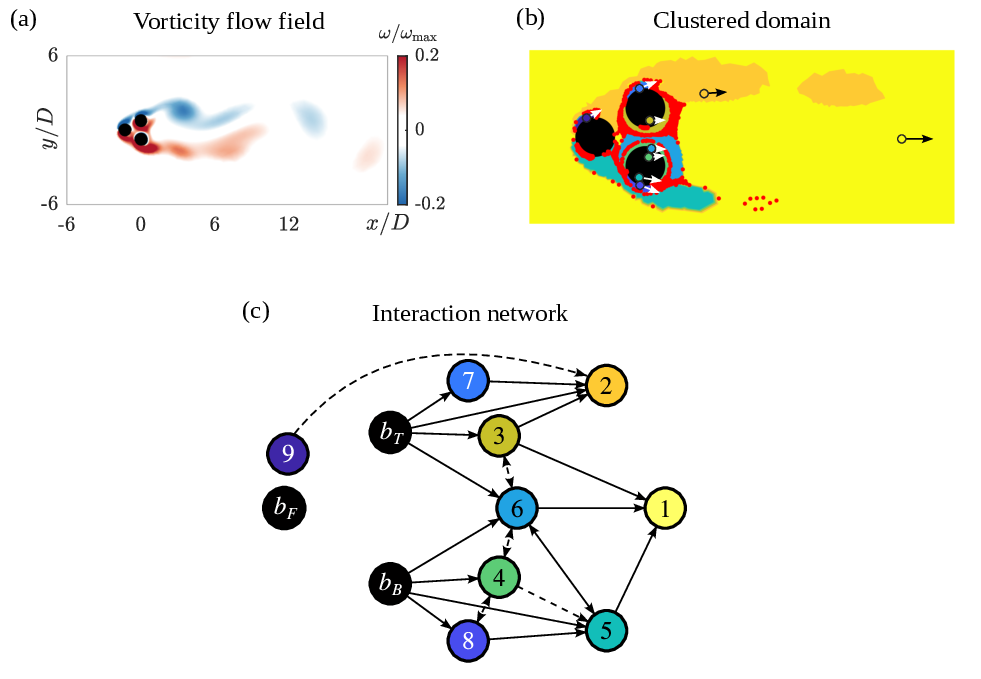}
    \caption{
    Flow field partitioning for the fluidic pinball flow.
    (a) Instantaneous vorticity field.
    (b) Overlapping subdomains obtained with fuzzy $k$-means++.
    The overlapping regions are depicted in red.
    The dots are the centre of mass of the corresponding subdomain, and the arrows are the mean velocity of the subdomain.
    The colour of the arrows is adapted for readability.
    (c) Directed graph of the interaction network for the obtained partitioning.
    Control is indicated by black vertices.
    An arrow from subdomain $p$ to subdomain $q$ indicates that the structure of the model allows an influence of $p$ over $q$.
    A solid arrow means that this influence is effectively identified in the model,
    while a dashed arrow means that the model coefficients linking the two subdomains are zero.
    }
    \label{Fig:PinballConfiguration}
\end{figure}
Figure~\ref{Fig:PinballConfiguration}(a) displays an instantaneous snapshot of the flow.
The flow consists of three cylinders arranged in an equilateral triangle configuration, with the vertex pointing upstream.
The numerical simulations are carried out using an in-house finite-element method solver that is third-order accurate in time and space~\citep{deng2020jfm}.
All quantities are normalised with the cylinder diameter $D$, the oncoming velocity $U_{\infty}$, and the density $\rho$.
The Reynolds number is set to $\Rey=30$.
Control is achieved by the sinusoidal rotation of the rear cylinders with incommensurable frequencies.
Top and bottom cylinders rotate at $f_{c1}=\sqrt{\pi}f_0 \approx 0.16$ and $f_{c2}=\pi f_0 \approx 0.28$, respectively, with $f_0=0.088$ is the unforced vortex shedding frequency.
In the following, $\tilde{T}$ designates convective time units.

For the modelling, 5000 snapshots, sampled every $\Delta t=0.1$, are used.
These are the first 5000 snapshots of the 10000-snapshot dataset used in Part~1.
Correlated snapshots contributed little to the convergence of the statistics,
so a reduced set is employed to alleviate the computational load.
The data is split into two parts: the first 75\% forms the training dataset, and the remaining 25\% forms the testing dataset.

\subsection{Domain partitioning}
Nine subdomains are considered, as in Part~1, although in this case with overlap as discussed in \S \ref{Sec:Methodology}. 
The subdomains correspond to those of Part~1 without overlap.
Note that the asymmetric distribution of the subdomains is expected due to the difference in the control frequency imposed on the top and bottom cylinders. Thus, the extension of their wake stretches or shortens depending on the actuation frequency~\citep{he2000active}. This effect was previously discussed in Part 1.
Also, subdomain $\mathcal{D}_2$ is no longer connected but split into two regions.
This may be explained by a slight shift in the cluster centroids due to overlapping points.
Compared with non-overlapping clustering, overlapping subdomains affect the centroids in two ways.
First, the spatial extension of the subdomains may be larger, thereby shifting the location of the centroids.
Second, the points in the overlapping regions have a different weight on the centroids, thus causing their potential displacement.
The shifting of the centroids affects, in turn, the associated cluster, thus causing the difference in the subdomain between the overlapping and non-overlapping versions.

\subsection{Model structure}
Figure~\ref{Fig:PinballConfiguration}{(c)} displays the interaction network related to this domain partitioning.
We note four groups of subdomains.
The first group includes subdomains that share points with the cylinders: $\mathcal{D}_{3}$, $\mathcal{D}_{4}$, $\mathcal{D}_6$, $\mathcal{D}_{7}$ and $\mathcal{D}_{8}$.
Most of them also share a mutual interaction with their neighbours, except for subdomains $\mathcal{D}_{7}$.
The second group consists of subdomains that are indirectly connected to the cylinders through the subdomains of the first group, while also receiving a direct actuation contribution: $\mathcal{D}_2$ and $\mathcal{D}_{5}$.
The third group is subdomain $\mathcal{D}_1$ only; it is related to the far-field flow and not directly connected to the cylinders.
Finally, the fourth group is subdomain $\mathcal{D}_{9}$; it is not affected by any other subdomain.
The front cylinder does not rotate; hence, its actuation vertex $b_F$ in figure~\ref{Fig:PinballConfiguration}{(c)} is isolated and carries no edge.
A spectral analysis of the leading \ac{POD} mode shows that the dynamics of $\mathcal{D}_{9}$ are related to the frequency of the top cylinder, as similarly identified in Part~1 using \ac{ST-CNM}.
The loss of connection between this subdomain
and the top cylinder shows the limits of the chosen criterion for identifying the influences of the subdomain.%
The latter case
illustrates a limitation of a purely energy-based selection: a region whose leading mode was shown in Part 1 to be spectrally locked to the top-cylinder forcing is here reduced to its mean flow because its fluctuating energy is negligible at the global scale. Energy is thus a proxy for, but not equivalent to, dynamical relevance. A simple safeguard, not pursued here, would be to enforce a minimum number of modes per subdomain, or to complement the energy ranking with a measure of spectral coherence.
A more effective criterion, based, for instance, on the transition probability matrix for each subdomain, may be investigated in the future.

The method for selecting the number of modes per subdomain attributes zero modes to subdomain $\mathcal{D}_{9}$, i.e., the dynamics of this subdomain are reduced to the mean flow.
For this controlled case, the \acp{SCC} are identified starting with the subdomains connected to the rotating cylinders: 
$\{\mathcal{D}_{3},\mathcal{D}_{4},\mathcal{D}_{5},\mathcal{D}_6,\mathcal{D}_{8}\}$,
$\{\mathcal{D}_1\}$,
$\{\mathcal{D}_{9}\}$,
$\{\mathcal{D}_{7}\}$,
and $\{\mathcal{D}_2\}$.

\begin{figure}[t!]
    \centering
    \includegraphics[scale = 1]{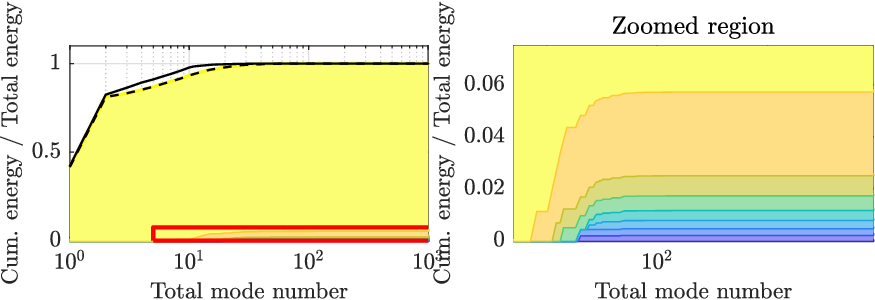}
    \caption{Cumulative modal energy for the fluidic pinball, normalised by the total energy.
    The shaded areas are coloured according to the contribution of each subdomain: $\mathcal{D}_1$ \legendcircle{parula1}, $\mathcal{D}_2$ \legendcircle{parula2}, $\mathcal{D}_3$ \legendcircle{parula3}, $\mathcal{D}_4$ \legendcircle{parula4}, $\mathcal{D}_5$ \legendcircle{parula5}, $\mathcal{D}_6$ \legendcircle{parula6}, $\mathcal{D}_7$ \legendcircle{parula7}, $\mathcal{D}_8$ \legendcircle{parula8}, and $\mathcal{D}_9$ \legendcircle{parula9}. The solid black line (\legendline{black}) represents the reference cumulative energy of the global (full-domain) \ac{POD} modes. The dashed black line (\legendline{black, dashed}) represents the cumulative energy obtained from the subdomain \ac{POD} modes ordered by their energy content. The left panel shows the total cumulative energy reconstructed from the subdomain \ac{POD} modes, while the right panel provides a zoomed-in view marked in red (\legendline{red}) to better appreciate the energy distribution of the higher-order modes.
    }
    \label{Fig:FPEnergy}
\end{figure}
Figure~\ref{Fig:FPEnergy} displays the cumulative energy for the global and local \ac{POD}.
For the local approach, all local modes across all subdomains are pooled and ranked by energy.
In this study, the number of modes for each subdomain is taken so that 99\% of the total energy is reconstructed.
This results in subdomains with 0 modes ($\mathcal{D}_{9}$),
1 mode ($\mathcal{D}_{3}$, $\mathcal{D}_{4}$, $\mathcal{D}_6$, $\mathcal{D}_{7}$ and $\mathcal{D}_{8}$),
2 modes ($\mathcal{D}_{5}$),
4 modes ($\mathcal{D}_2$) and 16 modes for $\mathcal{D}_1$.
Interestingly, the global model only requires 14 modes.
We recall that the modes are selected based on their energy content regardless of their subdomain of origin.
In this case, the modes of subdomain $\mathcal{D}_1$ have the most energy (due to their spatial extension), therefore, they are prioritised when reconstructing the energy.
It is worth noting that the global model is not more compact than the local one.
In fact, with 14 modes, subdomain $\mathcal{D}_1$ reconstructs 99.11\% of the subdomain energy and with 16 modes, 99.44\%.
The resulting compound model to learn contains 27 variables.

For this case, a simple constant-linear compound model is considered.
The structure of the model is:
\begin{subequations}
\begin{eqnarray}
\dot{\bm{a}}^{[p]} &=& \bm{c}_0^{[p]} + L^{[p]} \> \bm{a}^{[p]}
        \\ & & + \sum_{q \in \mathcal{N}(p)} \tilde{L}^{[p,q]} \> \bm{a}^{[q]}
        \\ & & + L_b^{[p]} \> [\bm{b}, \> \dot{\bm{b}}]^{T},
        \label{Eq:FPModel}
\end{eqnarray}
\label{Eq:FPModelStructure}
\end{subequations}

\noindent where $\bm{c}_0^{[p]}$ is a vector of constant terms,
$L^{[p]}$ denote the matrix of linear coefficients for subdomain $p$, also referred to as linear operator,
$\tilde{L}^{[p,q]}$ is the matrix of interaction coefficients encoding the influence of the temporal coefficients of subdomain $q$ on those of subdomain $p$,
and $L_b^{[p]}$ contains the coefficients for the control term.
For the control, the actuation command $\bm{b}$ and its time derivative $\dot{\bm{b}}$ are assumed sufficient to reconstruct any phase of the flow, anticipating hypothetical time delays.
The set $\mathcal{N}(p)$ collects the indices of all subdomains that influence subdomain $p$, as determined from the interaction network.

\subsection{Model identification}
The model is identified sequentially, following the \acp{SCC}.
The sparsity coefficient is optimised for each subdomain by sweeping a range of parameters from 1 to $10^{-3}$ and including 0.
The reconstruction error between the model and the ground truth for the training and the testing data is 36.87\% and 44.19\%, respectively.
The integration time is 375 and 125 time convective units for the training and testing data, respectively.
The error is computed over a single trajectory.
The reconstruction error of the \ac{LOR} with the same number of modes per subdomain is 5.40\%.

\begin{figure}[t!]
    \centering
    \includegraphics[scale = 1]{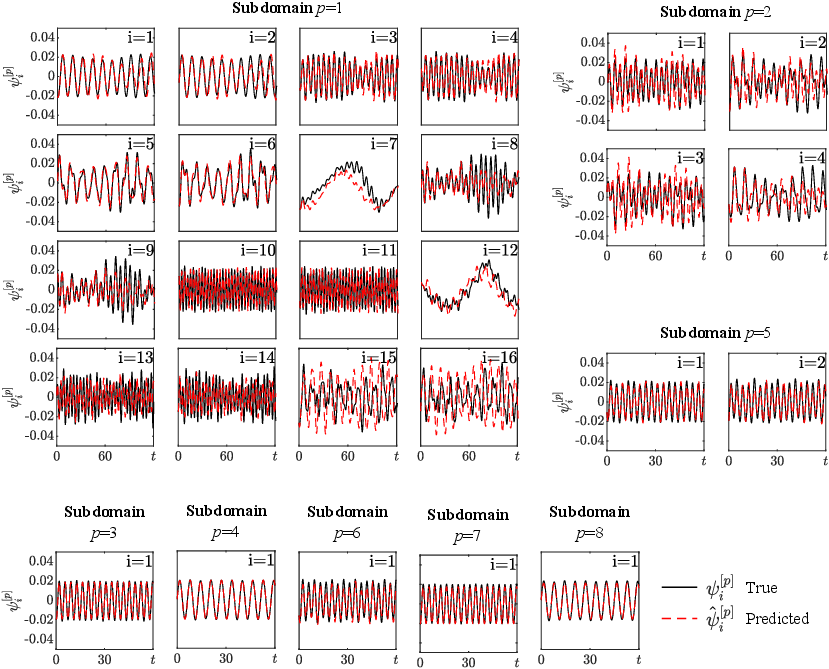}
    \caption{
    Prediction of the temporal modes for the fluidic pinball with the compound local modelling method.
    Each subdomain may include zero, one or several modes.
    The time window varies between modes to aid visualisation.
    The solid black line (\legendline{black}) represents the reference data. The dashed red line (\legendline{red, dashed}) represents the prediction.
    }
    \label{Fig:FP_TimeSeries}
\end{figure}
Figure~\ref{Fig:FP_TimeSeries} presents the temporal modes $\psi_i$ (normalised time coefficients), showing agreement between the integrated model and the ground truth for the test dataset. Spectral analysis further confirms that the model accurately reconstructs the dominant features of the flow, capturing the dominant frequencies of all modes and preserving the underlying phase-space structure. However, unresolved harmonics lead to an accumulation of phase drift over time, limiting the accuracy of the model in reproducing individual trajectories over long prediction horizons.
The reconstruction error is mainly due to the subdomain $\mathcal{D}_2$, where the L$_2$ error between time series goes from 41.59\% to 68.97\% between the training and the testing data.
These discrepancies are attributed to a phase shift due to unresolved harmonics. 
Moreover, subdomain $\mathcal{D}_1$ includes modes whose dominant frequencies are $f_{c1}$ ($\psi_{3}^{[1]}$, $\psi_{4}^{[1]}$, $\psi_{8}^{[1]}$ and $\psi_{9}^{[1]}$) and $f_{c2}$ ($\psi_{10}^{[1]}$, and $\psi_{11}^{[1]}$), indicating that the control information is propagated through the subdomains $\mathcal{D}_{3}$, $\mathcal{D}_{5}$ and $\mathcal{D}_6$.

\subsection{Model interpretation}
\begin{figure}[t!]
    \centering
    \includegraphics[width=0.95\linewidth]{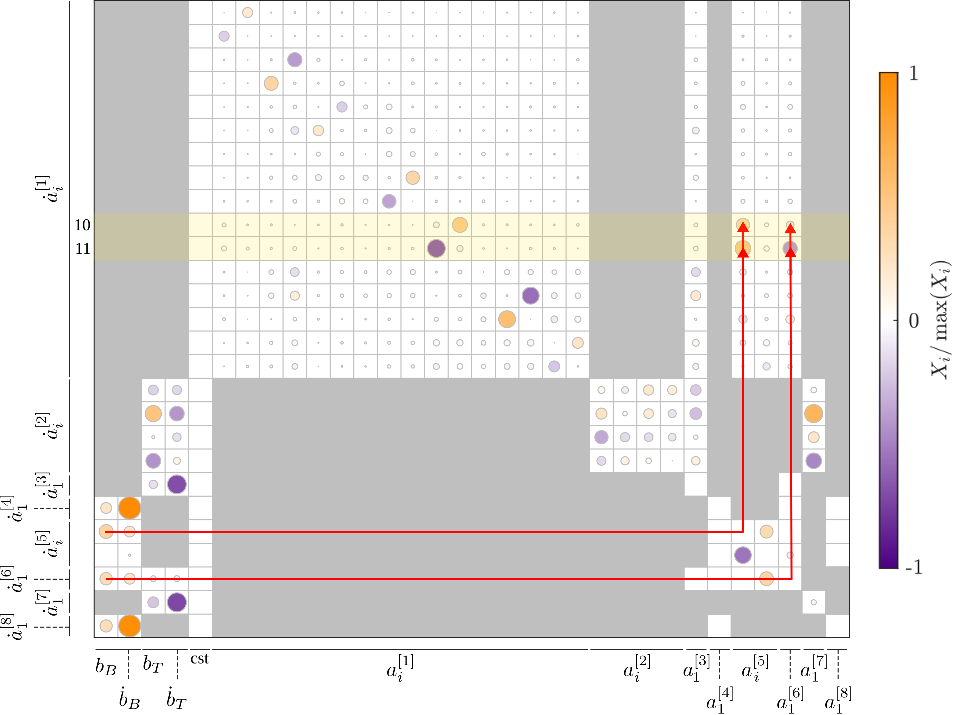}
    \caption{
    Representation of the compound local model parameters for the fluidic pinball.
    Each square depicts the contribution of the variable at the bottom
    (actuation command, e.g., $b_T$ or $b_B$, mode $i$ of subdomain $p$, $a_i^{[p]}$) on the variable on the left (time derivative of mode $j$ of subdomain $q$, $\dot{a}_j^{[q]}$.
    The grey regions indicate coefficients that are set to 0 due to constraints, essentially when a subdomain or actuator does not affect another subdomain.
    The magnitude of the coefficient is depicted by the size of the dot (the larger, the greater) and the value by the colour (orange for positive, purple for negative).
    Note that $a_i^{[9]}$ is omitted as the model does not include any modes for subdomain $\mathcal{D}_{9}$.
    The red arrows indicate examples of propagation of control from one cluster to the other.
    }
    \label{Fig:FP_Coefficienits}
\end{figure}
Figure~\ref{Fig:FP_Coefficienits} shows the parameters of the compound local model.
Subdomains $\mathcal{D}_{4}$ and $\mathcal{D}_{8}$ are only affected by the control of the bottom cylinder.
Both $b_B$ and $\dot{b}_B$ affect modes $a_1^{[4]}$ and $a_1^{[8]}$.
Expectedly, the time derivative of the actuation command $\dot{b}_B$ has a stronger correlation with the time derivatives of the time coefficients.
The additional contribution of $b_B$ is interpreted as a phase correction.
A similar influence can be observed from the top cylinder on subdomains $\mathcal{D}_{3}$ and $\mathcal{D}_{7}$,
except that mode $a_1^{[7]}$ has a negative self-interaction coefficient, indicating a decay.

Subdomain $\mathcal{D}_2$ is affected directly and indirectly by the top cylinder through $b_T$, and subdomains $\mathcal{D}_{3}$ and $\mathcal{D}_{7}$.
For subdomain $\mathcal{D}_1$, the linear operator shows a complex interaction between modes
with pairs of modes that suggest the advection of vortical structures.
Interestingly, modes $a_{10}^{[1]}$ and $a_{11}^{[1]}$ (highlighted in yellow in figure~\ref{Fig:FP_Coefficienits}) display negative diagonal values indicating a decay of the amplitude of the modes.
This decay seems to be compensated by the influence of modes $a_1^{[5]}$, and $a_1^{[6]}$ 
as denoted by the large value of the coupling coefficients.
Subdomain $\mathcal{D}_{5}$ is affected by the influence of the bottom cylinder, self-interactions and a contribution from $a_1^{[6]}$.
The self-interaction suggests there is an oscillatory motion described by modes $a_1^{[5]}$ and $a_2^{[5]}$ that is modulated by the actuation command $b_B$.
Subdomain $\mathcal{D}_6$ is located halfway between the two rear cylinders and is affected by both actuation and the second mode of subdomain $\mathcal{D}_{5}$.
A spectral analysis shows that subdomains $\mathcal{D}_6$ and $\mathcal{D}_{5}$ display a dominant peak at $0.192$, while $a_{10}^{[1]}$ and $a_{11}^{[1]}$ also show $0.192$ as the secondary peak in their spectra.
This frequency may result from a triadic interaction ($3f_{c1}-f_{c2} \approx 0.191$) and be encoded in $\mathcal{D}_6$. It is then propagated to $\mathcal{D}_{5}$ and $\mathcal{D}_1$ through linear interaction.
This intricate interaction between subdomains supports the soundness of the identified interaction network and validates its need to accurately reconstruct the global dynamics of the flows.

\begin{figure}[t!]
    \centering
    \includegraphics[width=\linewidth]{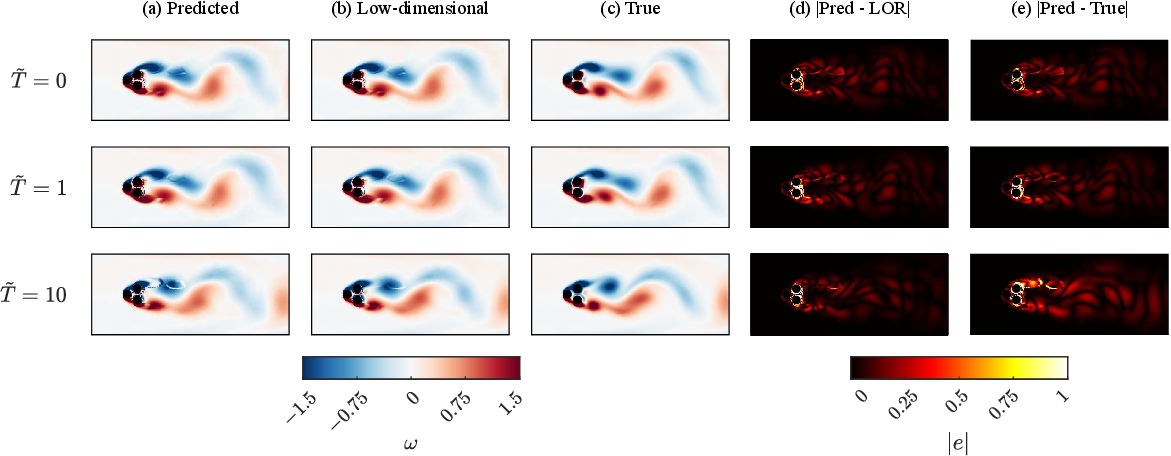}
    \caption{
    Vorticity fields for the fluidic pinball (a) predicted by the compound local modelling method,
    (b) reconstructed with a local low-order representation and (c) true data.
    The initial condition at $\tilde{T}=0$ is obtained from the same snapshot in the test data set.
    $\tilde{T}$ designates the nondimensional time.
    The low-order reconstruction is obtained with the same number of modes as the compound local model. The difference between the predicted flow fields and the \ac{LOR}, and between the predicted and the true flow fields, are depicted in (d) and (e), respectively.
    }
    \label{Fig:FP_Fields}
\end{figure}
Figure~\ref{Fig:FP_Fields} shows that, qualitatively, the compound local model achieves a good reconstruction of the flow field.
Compared with the \ac{LOR},
the shape of the vortices is well predicted.
At $\tilde{T}=10$, although the shear layer downstream of the top cylinder is not as smooth as the \ac{LOR},
the overall structures are reproduced.
The discontinuities observed in the prediction and the \ac{LOR} are due to the differing numbers of modes per subdomain.
As different amounts of energy are reconstructed per subdomain, there is a discontinuity in the resulting velocity field, which is all the more highlighted when computing the vorticity field.
Note that the discontinuities remain even if a \ac{LOR} is performed with the same number of modes per subdomain.
This is explained by the different energy ratios reconstructed in each subdomain for the same number of modes.
The discontinuities smooth out as the number of modes increases.
Another source of discontinuities is inaccuracy in estimating the \ac{POD} coefficients.
This is evident in the prediction at $\tilde{T}=10$, where the shear layer downstream of the top cylinder displays discontinuities which are not present in the low-order reconstruction.

Interestingly, the prediction better reconstructs the elongated vortex downstream than the \ac{LOR}.
The prediction is thinner, while the \ac{LOR} yields a larger vortex at the tip. 
Finally, at $\tilde{T}=10$, the vorticity around the top cylinder is positive for the model prediction and the \ac{LOR}, while the true data shows negative vorticity.
Again, this is an effect of the low number of modes per subdomain (only one mode is used in subdomain $\mathcal{D}_{3}$).




%

\section{Modelling of an experimental jet flow}\label{Sec:Jet}
In this section, we demonstrate the compound local model methodology on an experimental jet flow.
\subsection{Data set} \label{Sec:Jet_DataSet}
The configuration is the one described in \cite{LiHuQ2026manuscript} and briefly summarised here. The flow is a water jet in a $80 \times 60 \times 40\;\si{cm}^3$ tank with bulk velocity $U_b \approx 0.11\;\si{m/s}$, a nozzle exit diameter of $D = 0.03\;\si{m}$, and a corresponding Reynolds number $Re \approx 3300$. Velocity fields are measured with planar \ac{PIV}. This dataset constitutes a challenging test case, as the inherently three-dimensional flow is described by two-dimensional, two-component velocity fields. For further details on the experimental configuration, we refer the reader to Part~1 of this study \citep{LiHuQ2026manuscript}.

For this study, $10\,000$ snapshots sampled at approximately $\SI{90}{\hertz}$ are considered, corresponding to $\SI{110}{\second}$ of acquisition or more than $400$ convective time units. The coherence time of the data, quantified with the first value of the envelope of the autocorrelation function of the velocity field falling below $0.05$, is $T_c = \SI{0.41}{\second}$, or equivalently $\tilde{T}_c = 1.51$ convective time units. The coherence time defines an upper limit for the prediction horizon. Note that the dataset differs from that of Part 1 \citep{LiHuQ2026manuscript}, where $5\,000$ snapshots subsampled by a factor of $4$ were employed. In Part 2, the full temporal resolution is retained to enable accurate estimation of the time derivatives required by the regression. 

\subsection{Domain partitioning}
\begin{figure}[t!]
    \centering
    \includegraphics[width = 0.9\textwidth]{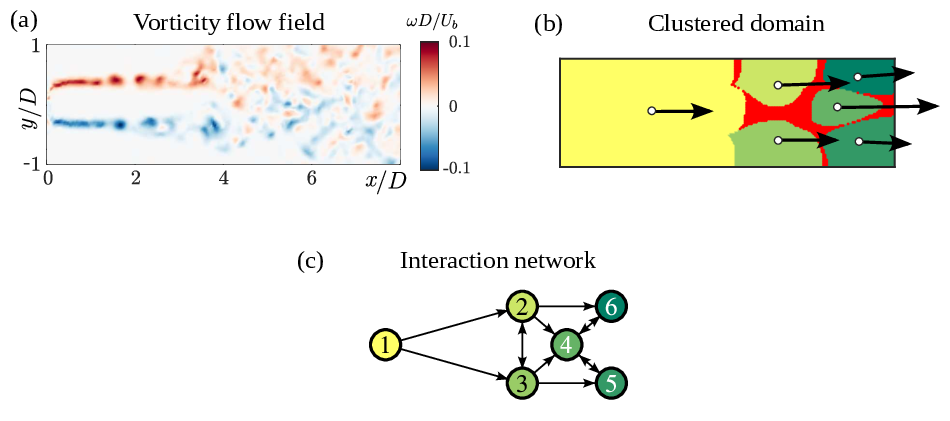}
    \caption{
    Flow field partitioning for the jet flow.
    (a) Instantaneous vorticity field obtained with PIV.
    (b) Overlapping subdomains.
    The overlapping regions are depicted in red.
    (c) Interaction network.
    }
    \label{Fig:JetFlowPartitioning}
\end{figure}
The spatial partitioning is recomputed on the present data.
Figure~\ref{Fig:JetFlowPartitioning} shows an instantaneous snapshot of the flow alongside the partitioned subdomains and the interaction network.
Six subdomains are considered for the partitioning, consistent with Part~1.
Departing from that work, an overlap between subdomains is introduced here by activating the fuzziness parameter, with the clustering parameters $m$ and $\mu$ chosen such that approximately $10\%$ of the points belong to overlapping regions.
The resulting subdomains are geometrically consistent in shape and location with those of Part~1.
Despite the asymmetry of the configuration~\citep{LiHuQ2026manuscript},
the interaction network exhibits a symmetric influence between subdomains. An analysis of the network topology reveals three strongly connected components: $\{\mathcal{D}_1\}$, $\{\mathcal{D}_{2}, \mathcal{D}_{3}\}$, and $\{\mathcal{D}_{4}, \mathcal{D}_5, \mathcal{D}_6\}$.
The model identification therefore proceeds sequentially, starting with $\mathcal{D}_1$, followed by $\mathcal{D}_{2}$ and $\mathcal{D}_{3}$ simultaneously, and finally $\mathcal{D}_{4}$, $\mathcal{D}_5$, and $\mathcal{D}_6$ simultaneously.
Subdomain $\mathcal{D}_{4}$, located at the centre of the network, is expected to exhibit the most complex dynamics owing to its coupling with the largest number of neighbouring regions.

\subsection{Model structure}
For this study, a constant-linear-quadratic model is adopted for the intrinsic dynamics of each subdomain, while the inter-subdomain interactions are modelled with linear terms only.
As no control input is present, the corresponding group of terms is omitted. The resulting model structure is given by:

\begin{equation}
\begin{aligned}
\dot{\bm{a}}^{[p]} &= \bm{c}_0^{[p]} + L^{[p]} \, \bm{a}^{[p]}
        + Q^{[p]} (\bm{a}^{[p]} \otimes \bm{a}^{[p]}) \\
&\quad + \sum_{q \in \mathcal{N}(p)} \tilde{L}^{[p,q]} \, \bm{a}^{[q]} ,
\end{aligned}
\label{Eq:JetModelStructure}
\end{equation}

\noindent where the terms play the same role as in equation~\eqref{Eq:FPModelStructure} and where, in addition, the matrix $Q^{[p]}$ denotes the quadratic coefficients of subdomain $p$, and
$\otimes$ the Kronecker product.

\begin{figure}[t!]
    \centering
    \includegraphics[scale = 1]{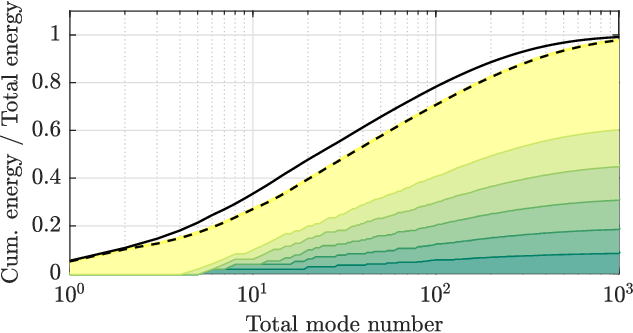}
    \caption{Cumulative modal energy for the jet, normalised by the total flow energy. The shaded areas are coloured according to the contribution of each subdomain:
     $\mathcal{D}_{1}$ \legendcircle{summer1},  $\mathcal{D}_{2}$ \legendcircle{summer2},  $\mathcal{D}_{3}$ \legendcircle{summer3},  $\mathcal{D}_{4}$ \legendcircle{summer4},  $\mathcal{D}_{5}$ \legendcircle{summer5},  $\mathcal{D}_{6}$ \legendcircle{summer6}. The solid black line (\legendline{black}) represents the reference cumulative energy of the global (full-domain) \ac{POD} modes. The dashed black line (\legendline{black, dashed}) represents the cumulative energy obtained from the subdomain \ac{POD} modes ordered by their energy content.
     }
    \label{Fig:Jet_EnergyPlot}
\end{figure}
Figure~\ref{Fig:Jet_EnergyPlot} compares the cumulative energy resolved by a classical global \ac{POD}, computed over the entire domain (solid line), and by the local \ac{POD} approach, where modes from all subdomains are pooled and ranked by energy content (dashed line).
Note that the energy of each mode is computed by integrating the kinematic energy of the subdomain weighted by the membership function $w_k$.
The local approach resolves approximately the same amount of energy as the global counterpart for the first 3 modes, suggesting that most of the energy is concentrated in subdomain~$\mathcal{D}_1$
, which is corroborated by the results of Part~1.
Beyond 4 modes, the global approach recovers more energy per mode, as expected: a global mode tends to capture more total energy than a local one restricted to a subdomain.

For this study, the number of modes per subdomain is selected to reconstruct $60\%$ of the total energy with the partitioned-domain approach.
This choice balances dynamical fidelity against model parsimony.
The experimental jet carries measurement noise and small-scale turbulent fluctuations that are largely uncorrelated across snapshots,
so the high-order modes
would mostly resolve incoherent content with limited dynamical value.
This energy level is also close to the mode count at which
the local and global low-order reconstructions resolve the same amount of energy, i.e., near where the two cumulative-energy curves intersect, allowing a fair comparison.
One of the key benefits of the proposed methodology is the derivation of interpretable, low-complexity models relative to a dense global model.
The complexity of the model is quantified by the number of coefficients to identify.
It scales with the number of subdomains if we allow interactions, the order of the model, and the number of modes chosen for each subdomain.
Our starting point is the compound linear model (L1), i.e., where the intrinsic dynamics are described by a linear equation.
L1 requires a total of $752$ coefficients.

\subsection{Model identification}

The model coefficients are identified using $75\%$ of the dataset. The sparsity coefficient $\lambda$ is optimised by minimising the cost function $J = \langle \mathcal{E}(\hat{\bm{u}}) \rangle$, where $\langle \cdot \rangle$ denotes an ensemble average over 100 random initial conditions drawn from the training dataset, each integrated over $2T_c$. The integration horizon is deliberately set to $2T_c$ to avoid overfitting.
Indeed, optimising $\lambda$ over shorter horizons, such as $T_c$ or $T_c/2$, was found to degrade the test-set reconstruction error at $T_c/2$ for the global model.
A short optimisation horizon favours sparse models that fit the initial transient but do not sustain the correct dynamics.
The longer 2$T_c$ horizon penalises such overfitting, yielding models that remain accurate over the prediction window.

\begin{table}
    \centering
\resizebox{\textwidth}{!}{
\begin{tabular}{cccccccccccr}
Case
    & $N_{\mathcal{D}}$
    & \makecell{Poly.\\order}
    & \makecell{Subdomain \\interaction}
    & \makecell{$\mathcal{E}$ \\ $\pm$ std}
    & \makecell{$\mathcal{E}^{[1]}$}
    & \makecell{$\mathcal{E}^{[2]}$}
    & \makecell{$\mathcal{E}^{[3]}$}
    & \makecell{$\mathcal{E}^{[4]}$}
    & \makecell{$\mathcal{E}^{[5]}$}
    & \makecell{$\mathcal{E}^{[6]}$}
    & \makecell{Model \\ complex.}
    \\ 
\hline
\multicolumn{3}{l}{Global model}
& \multicolumn{8}{l}{Number of modes: 27}
\\
\hline
GLOR
    & -        
    & -        
    & -        
    & \makecell{64.2\% \\ $\pm$ 5.7\%}        
    & \makecell{59.4\% \\ $\pm$ 8.6\%}        
    & \makecell{67.9\% \\ $\pm$ 13.2\%}        
    & \makecell{68.1\% \\ $\pm$ 11.2\%}        
    & \makecell{68.6\% \\ $\pm$ 12.9\%}        
    & \makecell{68.6\% \\ $\pm$ 11.9\%}        
    & \makecell{72.3\% \\ $\pm$ 15.0\%}        
    & -        
    \\ [10pt]  
G1
    & 1        
    & 1        
    & \checkmark        
    & \makecell{66.8\% \\ $\pm$ 6.0\%}        
    & \makecell{63.5\% \\ $\pm$ 9.6\%}        
    & \makecell{70.6\% \\ $\pm$ 13.8\%}        
    & \makecell{71.2\% \\ $\pm$ 12.0\%}        
    & \makecell{69.9\% \\ $\pm$ 13.2\%}        
    & \makecell{69.5\% \\ $\pm$ 12.1\%}        
    & \makecell{72.8\% \\ $\pm$ 15.1\%}        
    & 756        
    \\ [10pt] 
G2
    & 1        
    & 1        
    & \checkmark        
    & \makecell{67.4\% \\ $\pm$ 6.1\%}        
    & \makecell{64.1\% \\ $\pm$ 10.0\%}        
    & \makecell{71.4\% \\ $\pm$ 14.3\%}        
    & \makecell{71.8\% \\ $\pm$ 12.2\%}        
    & \makecell{71.1\% \\ $\pm$ 13.4\%}        
    & \makecell{69.7\% \\ $\pm$ 11.9\%}        
    & \makecell{73.5\% \\ $\pm$ 15.3\%}        
    & 10962        
    \\
\hline
\hline
\multicolumn{3}{l}{Local model}
& \multicolumn{2}{r}{Number of modes for}
    & $\mathcal{D}_1$
    & $\mathcal{D}_2$
    & $\mathcal{D}_3$
    & $\mathcal{D}_4$
    & $\mathcal{D}_5$
    & $\mathcal{D}_6$
    &
\\
\multicolumn{5}{r}{}
    & 20        
    & 10        
    & 9        
    & 8        
    & 5        
    & 5        
    \\ 
\hline 
LLOR
    & -        
    & -        
    & -        
    & \makecell{58.1\% \\ $\pm$ 4.6\%}        
    & \makecell{51.1\% \\ $\pm$ 6.6\%}        
    & \makecell{61.3\% \\ $\pm$ 11.4\%}        
    & \makecell{65.3\% \\ $\pm$ 11.9\%}        
    & \makecell{62.6\% \\ $\pm$ 11.6\%}        
    & \makecell{65.2\% \\ $\pm$ 11.4\%}        
    & \makecell{68.0\% \\ $\pm$ 14.3\%}        
    & -        
    \\ [10pt]  
L1
    & 6        
    & 1        
    & -        
    & \makecell{62.7\% \\ $\pm$ 4.6\%}        
    & \makecell{57.5\% \\ $\pm$ 7.3\%}        
    & \makecell{67.3\% \\ $\pm$ 11.9\%}        
    & \makecell{70.1\% \\ $\pm$ 12.3\%}        
    & \makecell{66.8\% \\ $\pm$ 12.6\%}        
    & \makecell{67.3\% \\ $\pm$ 11.5\%}        
    & \makecell{69.7\% \\ $\pm$ 14.8\%}        
    & 752        
    \\ [10pt] 
L2
    & 6        
    & 2        
    & -        
    & \makecell{62.6\% \\ $\pm$ 4.6\%}        
    & \makecell{57.6\% \\ $\pm$ 7.2\%}        
    & \makecell{67.0\% \\ $\pm$ 11.8\%}        
    & \makecell{69.8\% \\ $\pm$ 12.4\%}        
    & \makecell{67.0\% \\ $\pm$ 12.5\%}        
    & \makecell{67.3\% \\ $\pm$ 11.5\%}        
    & \makecell{69.6\% \\ $\pm$ 14.8\%}        
    & 6345        
    \\ [10pt] 
L1-I
    & 6        
    & 1        
    & \checkmark        
    & \makecell{62.3\% \\ $\pm$ 4.6\%}        
    & \makecell{57.5\% \\ $\pm$ 7.3\%}        
    & \makecell{66.3\% \\ $\pm$ 11.5\%}        
    & \makecell{69.2\% \\ $\pm$ 11.8\%}        
    & \makecell{65.7\% \\ $\pm$ 12.4\%}        
    & \makecell{66.9\% \\ $\pm$ 11.8\%}        
    & \makecell{69.7\% \\ $\pm$ 14.5\%}        
    & 1719        
    \\ [10pt] 
L2-I
    & 6        
    & 2        
    & \checkmark        
    & \makecell{62.3\% \\ $\pm$ 4.6\%}        
    & \makecell{57.6\% \\ $\pm$ 7.2\%}        
    & \makecell{66.2\% \\ $\pm$ 11.7\%}        
    & \makecell{69.1\% \\ $\pm$ 12.0\%}        
    & \makecell{66.2\% \\ $\pm$ 12.4\%}        
    & \makecell{66.9\% \\ $\pm$ 11.9\%}        
    & \makecell{69.9\% \\ $\pm$ 14.5\%}        
    & 7312        
    \\
\hline
L1-I-A 
    & 6        
    & 1        
    & -        
    & 62.9\%        
    & 57.5\%        
    & 67.7\%        
    & 70.1\%        
    & 68.4\%        
    & 67.4\%        
    & 69.8\%        
    & -        
    \\ 
L2-I-A 
    & 6        
    & 2        
    & -        
    & 62.8\%        
    & 57.6\%        
    & 67.0\%        
    & 69.9\%        
    & 68.9\%        
    & 67.4\%        
    & 69.8\%        
    & -        
    \\ 
L2-I-B 
    & 6        
    & 1        
    & \checkmark        
    & 62.3\%        
    & 57.5\%        
    & 66.3\%        
    & 69.3\%        
    & 65.9\%        
    & 66.9\%        
    & 69.8\%        
    & -        
    \\ 
L2-I-C 
    & 6        
    & 1        
    & -        
    & 62.9\%        
    & 57.5\%        
    & 67.0\%        
    & 70.1\%        
    & 68.7\%        
    & 67.4\%        
    & 69.8\%        
    & -        
    \\ 
\hline
\end{tabular}
}
\caption{Summary of the prediction error and uncertainty range for the global $\mathcal{E}$ and local $\mathcal{E}^{[p]}$ models
over the testing dataset of the jet flow.
The error associated to
\ac{GLOR} and \ac{LLOR}
correspond to the truncation error
for the low-order reconstruction of the global and local approaches, respectively.
To test the relevance of each term,
cases L1-I and L2-I have been tested without subdomain interaction (L1-I-A, L2-I-A),
zeroing the order-2 terms (L2-I-B) and simultaneously severing the subdomain interaction and zeroing the order-2 terms (L2-I-C).
The number of modes per subdomain is obtained with the pooled selection method of Appendix~\ref{App:JetModeSelection}: all local modes are ranked by energy and retained until 60\% of the total fluctuating energy is reconstructed. The global model retains 27 modes, so that the constant-linear global model (G1) has the same number of coefficients as the compound model L1.
}
    \label{Tab:Jet_TR_SummaryResults}
\end{table}
Table~\ref{Tab:Jet_TR_SummaryResults} summarises the modelling error for the compound local model computed as the ensemble average over 100 random initial conditions drawn from the testing dataset.
The global model of comparable complexity is included for reference.
The reconstruction error $\mathcal{E}$ is evaluated over half the coherence time, $T_c/2$.
The \ac{LLOR} achieves a lower error than the \ac{GLOR} with fewer modes per subdomain.
This result can be attributed to the decoupling of spatial structures with intrinsically distinct dynamics.
The first-order global model (G1) yields good reconstruction performance, approaching that of \ac{GLOR}.
The second-order global model (G2) exhibits a higher reconstruction error than G1, which is attributed to a suboptimal value of $\lambda$. Fine-tuning $\lambda$ is inherently challenging, as its optimisation requires integrating the model over a sufficiently long time to prevent overfitting.
In this study, $\lambda$ is selected from a logarithmic sweep of values ranging from $10^{-3}$ to $1$, including $0$.
The local compound models consistently outperform their global counterparts, and while the improvements in reconstruction error are moderate, they are achieved with equal or reduced model complexity, which is an advantage that also translates into enhanced physical interpretability.

At equal numbers of coefficients (G1 and L1, about 750 coefficients each), the partitioning alone reduces the prediction error from 66.8\% to 62.7\%.
This reduction stems mainly from the more compact local representation.
Note also that the standard deviation over the 100 initial conditions is lower for the compound models than for the global ones suggesting a better stability.

The most informative comparison is the effect of the subdomain interaction.
Adding the advection-based coupling (L1-I) lowers the global error from $62.7\%$ (L1) to $62.3\%$ while, more importantly, reducing the error of the downstream subdomains that receive the coupling
($\mathcal{D}_{2}$:
$67.3\% \rightarrow 66.3\%$;
$\mathcal{D}_{4}$:
$66.8\% \rightarrow 65.7\%$),
which validates the interaction network.
Removing the interaction from the first-order model (L1-I-A) and second-order model (L2-I-A) increases the global error from $62.3\%$ to $62.9\%$ and $62.8\%$, respectively, confirming the same trend.
The second-order terms, in contrast, have a marginal effect at this resolution: L1-I and L2-I both yield a global error of $62.3\%$,
and an analysis of the model (see \S~\ref{Sec:Jet_ModelInterpretation}) shows that the identified quadratic coefficients are negligible.
For this reason, we retain the constant-linear model with interaction (L1-I) as the flagship model, since it achieves the lowest global error with the fewest coefficients among the interacting models ($1719$ against $7312$ for L2-I).
The following analysis is based on this model.

It is worth emphasising the main contribution of the compound structure when using a constant-linear model. Formally, model L1-I is equivalent to a single global linear system with a block-sparsity pattern dictated by the partitioning and the interaction network. We do not expect additional expressiveness compared to a global linear method. The expected improvements include the following: (i) a physically-informed sparsity pattern that reduces the number of active coefficients; (ii) the possibility of local tuning of the regularisation; (iii) the direct attribution of each coefficient to a region or to a specific inter-region coupling, which favours interpretability. Consistently, being linear and predominantly dissipative (i.e. with mostly negative diagonal terms), the identified jet model cannot sustain the attractor indefinitely: free trajectories necessarily decay towards the mean flow. The present models are therefore to be intended as short-horizon predictors, which are adequate within the coherence time that bounds any prediction of this flow (\S~\ref{Sec:Jet_DataSet}) and within the receding horizons typical of predictive control.

\subsection{Model interpretation}\label{Sec:Jet_ModelInterpretation}
\begin{figure}[t!]
    \centering
    \includegraphics[width=0.7\linewidth]{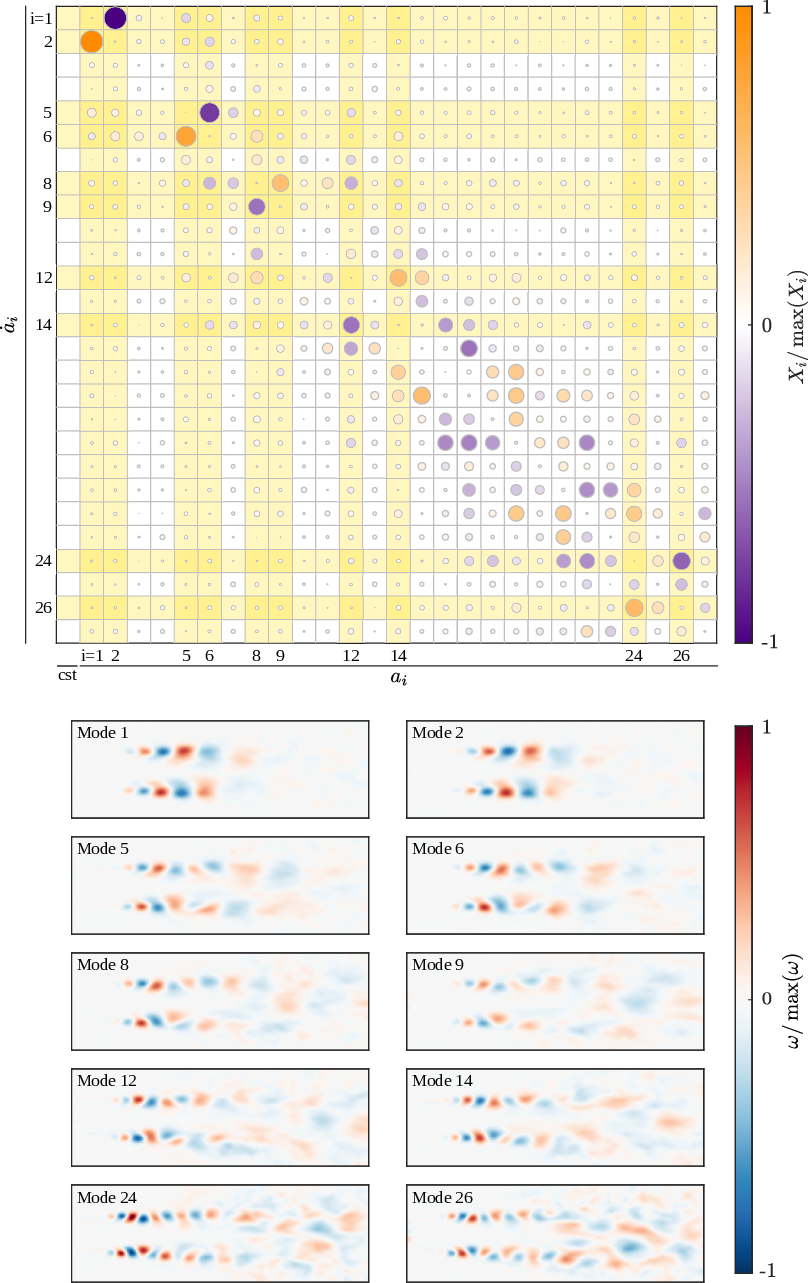}
    \caption{
    Representations of the parameters for the global model (G1) of the jet flow and vorticity fields for the modes associated with the largest coefficients.
    The magnitude of the coefficient is depicted by the size of the dot (the larger, the greater) and the value by the colour (orange for positive, purple for negative).
    The spatial modes displayed are highlighted in yellow.
    }
    \label{Fig:JetTR_Coeff_Global}
\end{figure}
In the following, we describe the dynamics using the coefficients identified from model L1-I.
First, let us describe the global model.
Figure~\ref{Fig:JetTR_Coeff_Global} shows that the matrix of coefficients, excluding the constant term, is mainly antisymmetric.
This suggests that the linear operator is almost energy-conserving, i.e.,
it generates mainly oscillatory dynamics, with little growth or decay.
This is corroborated by the pair of modes that exhibit a spatial shift of around $\SI{90}{\degree}$.
Modes 1 and 2 seem to describe the advection of vortex rings generated by the Kelvin-Helmholtz instability.
Subsequent modes appear to describe similar dynamics mixed with complex structures downstream.
This analysis shows that reconstructing the dynamics with a global approach requires a complex model with a large number of non-negligible coefficients.

\begin{figure}[t!]
    \centering
    \includegraphics[width=\linewidth]{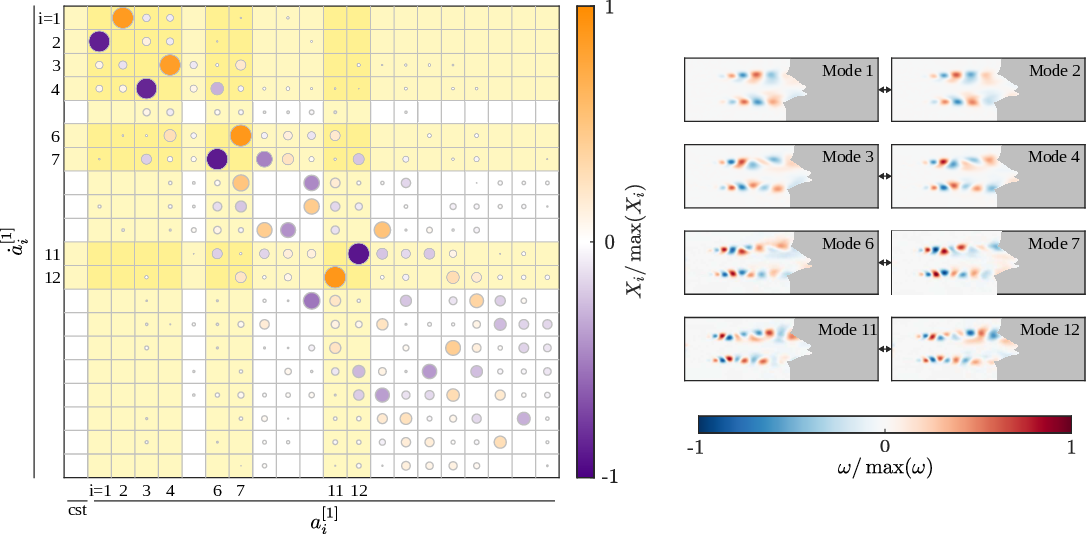}
    \caption{
Distribution of the coefficients for subdomain $\mathcal{D}_1$ of the jet flow local model (L1-I) and vorticity fields for the modes associated with the largest coefficients.
}
    \label{Fig:JetTR_Coeff_S1}
\end{figure}
For the analysis of the compound model,
we focus on subdomains $\mathcal{D}_1$ and $\mathcal{D}_{4}$ for conciseness.
The remaining subdomains are detailed in Appendix~\ref{App:JetAnalyseSubdomains}.
Subdomain $\mathcal{D}_1$ encompasses the potential core dominated by the advection of the vortex rings.
The coefficient matrix of linear self-interaction is almost antisymmetric (figure~\ref{Fig:JetTR_Coeff_S1}), as expected from the advective nature of the flow.
Four pairs of modes seem to dominate the dynamics, as indicated by their dominant coefficients.
Modes 1 and 2 are related to the advection of the structures generated by the Kelvin-Helmholtz instability of the shear layer.
Modes 3 and 4 share the same wavelength as modes 1 and 2, but with a more complex structure on the downstream part.
These modes may be related to vortex merging observed in Part~1 for the same subdomain.
The remaining modes have a wavelength that is half that of the previous one, indicating that they are higher harmonics.

\begin{figure}[t!]
    \centering
    \includegraphics[width=.85\linewidth]{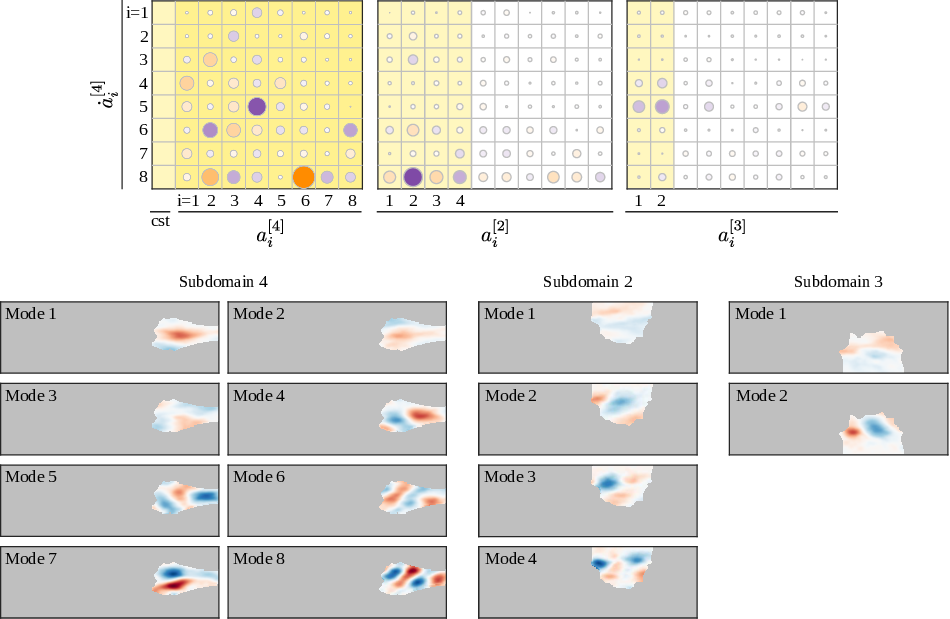}
    \caption{
    Distribution of the intrinsic and interaction coefficients for subdomain $\mathcal{D}_{4}$ of the jet flow local model (L1-I) and vorticity fields for the modes associated with the largest coefficients.
    Only the significant matrices of coefficients are displayed.
    The colourmaps are the same as in Figure~\ref{Fig:JetTR_Coeff_S1}.
    }
    \label{Fig:JetTR_Coeff_S2}
\end{figure}

Figure~\ref{Fig:JetTR_Coeff_S2} presents the coefficients governing the linear dynamics of $\mathcal{D}_{4}$, along with the linear influence of $\mathcal{D}_{2}$ and $\mathcal{D}_{3}$ on $\mathcal{D}_{4}$.
The self-interaction matrix deviates from antisymmetry in two notable respects: the diagonal terms are nonzero, and several modes exert influence on modes 5, 6, and 8.
The nonzero diagonal entries indicate the growth or decay rate of each mode.
Notably, all diagonal values are negative, signifying modal decay, with the sole exception of the first mode.
Inspection of the off-diagonal structure reveals coupled mode pairs: (1,4), (2,3), (4,5), (6,8), and (7,8). Among these, only pairs (4,5) and (6,8) appear to be physically associated with the advection of a coherent structure, as their corresponding spatial modes exhibit similar patterns offset by a phase shift.
Beyond the self-interaction terms, most modes of $\mathcal{D}_{4}$ exert a positive or negative influence on modes 5, 6, and 8.
Interestingly, the neighbouring subdomains $\mathcal{D}_{2}$ and $\mathcal{D}_{3}$ influence these same modes.
Specifically, modes 6 and 8 are affected by $\mathcal{D}_{2}$, while mode 5 is affected by $\mathcal{D}_{3}$.
This cross-subdomain coupling can be attributed to flow structures in modes 2, 3, and 4 of $\mathcal{D}_{2}$, and mode 2 of $\mathcal{D}_{3}$, which are spatially consistent with structures entering the domain $\mathcal{D}_{4}$. Overall, the dynamics of $\mathcal{D}_{4}$ exhibit considerable complexity, which the compound local modelling framework helps to systematically disentangle and interpret.

An analysis of the coefficient of the second-order model (L2-I) shows qualitatively identical linear matrices.
Although most of the quadratic coefficients are non-zero,
only a few quadratic terms are significant.
However, the error analysis above shows that these coefficients provide only marginal improvement. This should not be interpreted as the physical irrelevance of quadratic interactions, but rather a consequence of regression favouring linear terms at the present noise level.

\begin{figure}[t!]
    \centering
    \includegraphics[width=\linewidth]{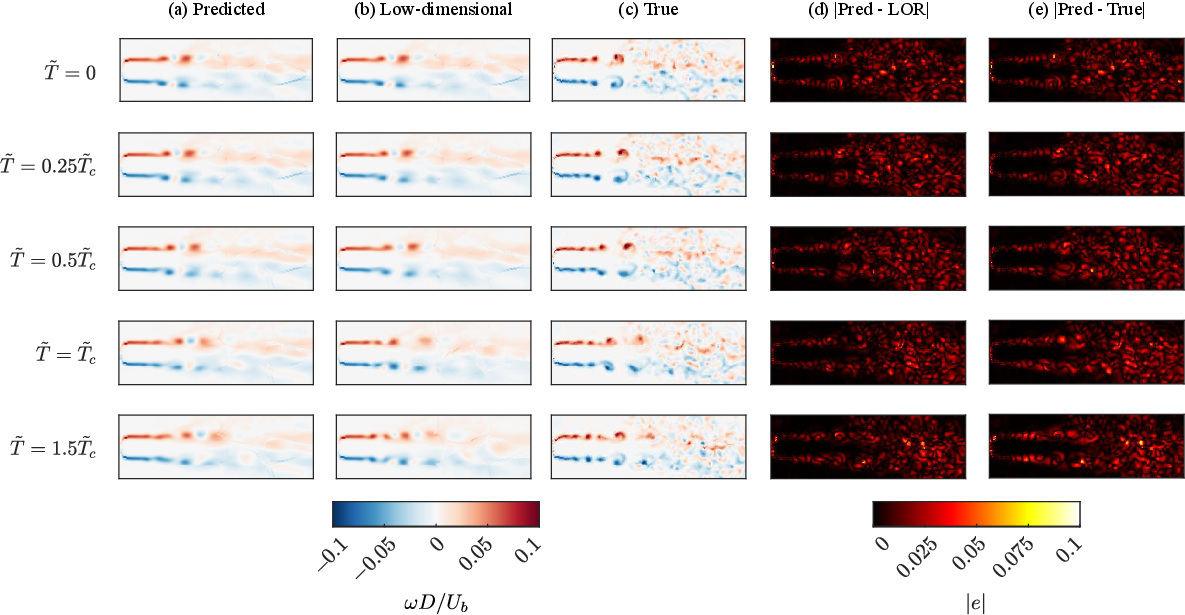}
    \caption{
    Vorticity fields for the jet flow (a) predicted by the compound local modelling method,
    (b) reconstructed with a local low-order representation and (c) true data.  The difference between the predicted flow fields and the \ac{LOR}, and between the predicted and the true flow fields, are depicted in (d) and (e), respectively.
    The time units are given in convective units.
    $\tilde{T}_c=1.51$ is the coherence time of the flow.
    The initial condition at $\tilde{T}=0$ is obtained from the same snapshot in the test data set.
    The initial snapshot is chosen so that the reconstruction error is similar to the median reconstruction error among 100 initial conditions.
    The low-order reconstruction is obtained with the same number of modes as the compound local model.
    }
    \label{Fig:JetTR_Fields}
\end{figure}

Figure~\ref{Fig:JetTR_Fields} shows that compound local modelling achieves a good reconstruction of the main features of the flow up to the coherence time $\tilde{T}_c$.
We recall that only 60\% of the energy is reconstructed; hence the lack of small structures downstream.
The advection of the ring vortex is well reproduced.
In particular, at $\tilde{T}=0.5\tilde{T}_c$, the train of small vortices forming in the shear layer is well-defined, though smoothed out in the \ac{LOR}.
The downstream structures are also reasonably reproduced.
The discontinuities are less pronounced compared to the fluidic pinball due to the similar number of modes employed for each subdomain.
At $\tilde{T}=\tilde{T}_c$, the structures start to differ.
The vortex train disappears from the prediction, and the detached vortices do not have the same intensity as in the \ac{LOR}.
At $\tilde{T}=1.5\tilde{T}_c$, the prediction loses coherence with the rest of the flow.
The predicted shear layers show a single large vortex, whereas the \ac{LOR} and the true data show two vortices.
This loss of coherence may be ascribed to the complex vortex pairing dynamics identified in ~\citet{LiHuQ2026manuscript}.

Lastly, figure~\ref{Fig:JetTR_Fields}(d) and figure~\ref{Fig:JetTR_Fields}(e) show the relative error reconstructed flow fields compared to the \ac{LOR} and the ground truth, respectively. It can be observed that the regions with larger errors are located in the shear layer of the flow and the mixing regions, mainly due to truncation errors arising from the removal of smaller-scale rotational structures. Moreover, further downstream, where the flow turbulence develops, the error spreads throughout the domain, although with lower intensity, primarily due to the lack of information about the smaller scales. Furthermore, it should be noted that the flow predicted by the compound model exhibits larger regions of error, which can be attributed to discontinuities arising at the interfaces between subdomains.

\section{Modelling of an experimental turbulent cavity flow}\label{Sec:TurbulentCavityFlow}
In this section, we demonstrate the benefits of compound modelling for a high-Reynolds-number flow, specifically a turbulent cavity flow.
This configuration differs from the previous two in three respects that make it a demanding test: the dynamics are turbulent and broadband at $\Rey \sim 10^5$, the flow is compressible ($\mathrm{Ma}=0.6$) with resonant Rossiter modes \citep{rossiter1964wind}, and the dominant mechanism of the flow, the Rossiter feedback, propagates upstream, i.e. against the direction assumed by the interaction network of \S~\ref{Sec:InteractionNetwork}.

\subsection{Data set}

\begin{figure}[t!]
    \centering
    \includegraphics[width=0.9\linewidth]{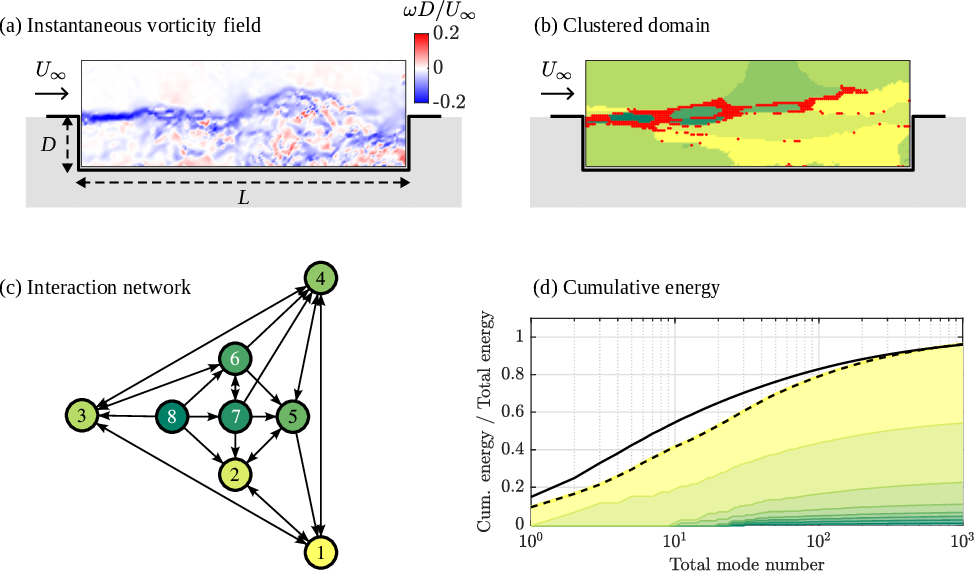}
    \caption{
    (a) Schematic of the turbulent cavity flow experiment from \citet{Zhang2020ef},
    with an instantaneous vorticity field in the field of view.
    (b) Spatial distribution of the subdomains and overlapping points (red dots), 
    (c) their interaction relationship and
    (d) associated cumulative energy.
    The subdomains are ranked with decreasing energy content:
    $\mathcal{D}_{1}$ \legendcircle{summer1_8},
    $\mathcal{D}_{2}$ \legendcircle{summer2_8},
    $\mathcal{D}_{3}$ \legendcircle{summer3_8},
    $\mathcal{D}_{4}$ \legendcircle{summer4_8},
    $\mathcal{D}_{5}$ \legendcircle{summer5_8},
    $\mathcal{D}_{6}$ \legendcircle{summer6_8},
    $\mathcal{D}_{7}$ \legendcircle{summer7_8},
    $\mathcal{D}_{8}$ \legendcircle{summer8_8}. The solid black line (\legendline{black}) is the reference cumulative energy of the global (full-domain) \ac{POD} modes.
    The dashed black line (\legendline{black, dashed}) shows the cumulative energy from the subdomain \ac{POD} modes, ordered by energy content.
    }
    \label{Fig:Cavity}
\end{figure}

The data used for this case comes from the turbulent cavity flow experiment by \citet{Zhang2020ef}.
The configuration consists of a cavity flow with aspect ratio $L/D=6$, where $L$ and $D$ are the length and height of the cavity, respectively, and $D=\SI{26.5}{\milli\meter}$.
Figure~\ref{Fig:Cavity}(a) shows the configuration.
The Mach number is set to ${\rm Ma}=0.6$.
The Reynolds number based on the step height is $3.3 \times 10^5$.
The flow is sampled with time-resolved \ac{PIV}.
The field of view covers the whole cavity and
the data is sampled at $\SI{16}{\kilo\hertz}$.
The resulting dataset displays broadband turbulence, dominant resonant Rossiter modes, and short-horizon predictability, making it a challenging test case for predictive modelling~\citep{Schmidt2026communitychallenge}. 

The far-field velocity is taken as the average velocity of the upper-left corner, $U_{\infty}=\SI{208.9}{\meter\per\second}$.
For this study, 12\,800 time-resolved snapshots are considered.
75\% of them are used to build the model, and the rest are used for testing.
The coherence time of the data is $T_c = 2.5 \times 10 ^{-4}\si{\second}$ which corresponds to $1.97$ convective time units.

\subsection{Domain partitioning}
\begin{figure}[t!]
    \centering
    \includegraphics[width=\linewidth]{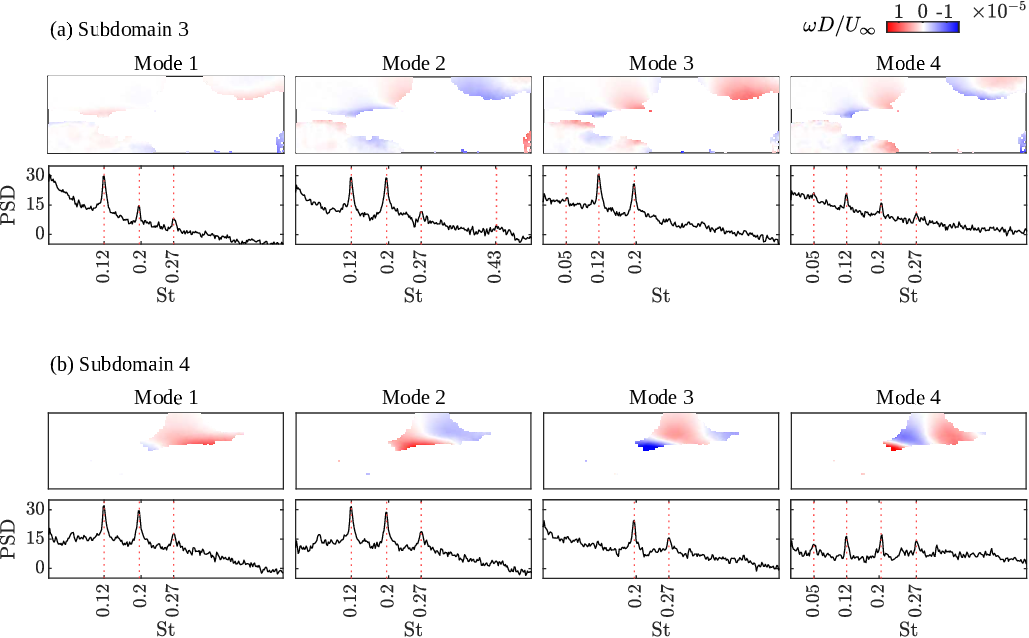}
    \caption{
    Description of (a) subdomain $\mathcal{D}_3$ and (b) subdomain $\mathcal{D}_4$ of the cavity flow experiment.
    Top: vorticity fields of the first four local \ac{POD} modes.
    Bottom: \ac{PSD} of the corresponding temporal coefficients.
    The dotted lines mark the Strouhal numbers of the Rossiter modes.
    }
    \label{Fig:Cavity_modes}
\end{figure}
The domain partitioning is performed with the same parameters as the fluidic pinball and the jet flow.
The residual variance associated with the spatial manifold suggests the spatial manifold is four-dimensional.
An optimisation of the number of clusters, as described in~\citet{LiHuQ2026manuscript}, partitions the domain into 8 subdomains (figure~\ref{Fig:Cavity}(b)).
The partitioning separates the mixing layer into five subdomains.
Four of them ($\mathcal{D}_{5}$, $\mathcal{D}_{6}$, $\mathcal{D}_{7}$, and $\mathcal{D}_{8}$) are narrow and located up to $4D$ downstream of the leading edge, and $\mathcal{D}_{2}$ is more elongated and reaches the trailing edge of the cavity.
The remaining three describe the outer ($\mathcal{D}_{3}$ and $\mathcal{D}_{4}$) and inner ($\mathcal{D}_{1}$) cavity flow.
Interestingly, the outer flow is divided into two non-trivial regions.
The vorticity fields of the first four modes (figure~\ref{Fig:Cavity_modes}) seem to indicate that $\mathcal{D}_{4}$ is prone to more intense vorticity fluctuations.
The Strouhal numbers 0.05, 0.12, 0.20 and 0.27 are close to the first four Rossiter modes predicted by theory \citep{Zhang2020ef}.
The spectral analysis shows that $\mathcal{D}_{3}$ is principally related to the second Rossiter mode (St=0.12), as it is present in all four modes,
while $\mathcal{D}_{4}$ is related to the third Rossiter mode (St=0.20).

\subsection{Model structure}

The interaction network, depicted in figure~\ref{Fig:Cavity}(c),
reveals a 3-layer structure that mirrors the organisation of the flow.
First, the outer layer, composed of subdomains $\mathcal{D}_{1}$, $\mathcal{D}_{3}$ and $\mathcal{D}_{4}$ that mutually interact with each other, represents the flow surrounding the mixing layer.
The middle layer ($\mathcal{D}_{2}$, $\mathcal{D}_{5}$, $\mathcal{D}_{6}$ and $\mathcal{D}_{8}$) interacts with the closest subdomains of the outer layer and propagates the dynamics in the downstream direction.
Finally, the core ($\mathcal{D}_{7}$) is the smallest subdomain and lies at the centre of the mixing layer, and the associated vertex is at the centre of the middle layer.
All subdomains are connected to four or more subdomains, resulting in one main \ac{SCC} comprising all subdomains except $\mathcal{D}_{8}$.
We recall that this network is built on an advection consideration and the relative position of the centre of mass of the subdomains with the overlapping regions,
and that the resulting interaction is not related to the physical origin of the dynamics.
In particular, the Rossiter mechanism relies on an upstream acoustic feedback from the trailing edge to the leading edge of the cavity, which the advection-based criterion cannot encode, since, in the current implementation, information only travels downstream. This configuration is therefore a stringent test of the robustness of the compound structure to a simplified interaction prior.

For the compound model, local modes are picked with the pooled selection method so that 60\% of the total energy is reconstructed (figure~\ref{Fig:Cavity}(d)).
The subdomains outside the mixing layer ($\mathcal{D}_{1}$, $\mathcal{D}_{3}$ and $\mathcal{D}_{4}$) have a larger number of modes than the remaining ones.
The maximum number of modes does not exceed 11.
As in the jet flow case,
the number of modes for the global model is chosen so that the complexity of the global linear model (G1) is closest to the complexity of the local linear model without interactions (L1).
This criterion gives 16 modes for the global model, corresponding to 61.9\% of the energy.
Like the jet (figure~\ref{Fig:Jet_EnergyPlot}), the local decomposition is less compact than the global one for the same total number of modes (figure~\ref{Fig:Cavity}(d)): 31 local modes are needed to reach 60\% of the energy, against 16 global modes.
The number of coefficients in the compound model is nevertheless much smaller because the quadratic terms scale with the square of the number of modes in each subdomain rather than with the square of the total number of modes.

\subsection{Model identification and prediction}
Due to the short coherence time of the flow, the model is trained and tested similarly to the jet flow,
i.e., the coefficients are identified on the training data, and the sparsity coefficients are optimised by evaluating 100 random initial conditions from the training data.
The errors displayed in table~\ref{Tab:Cavity_SummaryResults} are the average errors over 100 initial conditions taken in the testing data.
The integration time is the coherence time.

Interestingly,
contrary to the jet flow,
for almost all subdomains, \ac{GLOR} achieves a better reconstruction than \ac{LLOR}.
This may be explained by the following reasons.
First, the global approach reconstructs slightly more energy than the local one: 61.9\% for the global approach against 60.3\% for the local approach.
thus reconstructing, de facto, less energy.
Second, the partitioning only partially separates regions with different dynamics.
The limited spatial separation of the dynamics may be due to global dynamics enforced by acoustic feedback.
In other words, there are no confined regions where the dynamics can be described more efficiently than the rest of the domain.
This is also corroborated by the gap between the cumulative energies in figure~\ref{Fig:Cavity}(d) for a low total number of modes.

As expected, order-2 models achieve a lower reconstruction error than their order-1 counterparts.
The best compound model is L2-I, coupling local models of order 2 with interaction terms.
The best global and compound models achieve an error of 61.2\% and 63.6\%, respectively.
The difference in performance is within the standard deviation over the 100 initial conditions.
Note that the standard deviation for the reconstruction error of the complete flow field is comparable for all models,
indicating that all models have comparable variability.

The compound model reduces the complexity by 21\% compared to the global model (from 1930 coefficients for L2-I to 2448 coefficients for G2)
and locally the flow is described with fewer modes.
Thus, even with such a complex flow with broadband turbulence,
the compound local modelling approach achieves prediction capabilities comparable to global approaches but with a simpler representation.

\begin{table}
    \centering
\resizebox{\textwidth}{!}{
    \begin{tabular}{cccccccccccccr}
Case
    & $N_{\mathcal{D}}$
    & \makecell{Poly.\\order}
    & \makecell{Subdomain \\interaction}
    & \makecell{$\mathcal{E}$ \\ $\pm$ std}
    & \makecell{$\mathcal{E}^{[1]}$}
    & \makecell{$\mathcal{E}^{[2]}$}
    & \makecell{$\mathcal{E}^{[3]}$}
    & \makecell{$\mathcal{E}^{[4]}$}
    & \makecell{$\mathcal{E}^{[5]}$}
    & \makecell{$\mathcal{E}^{[6]}$}
    & \makecell{$\mathcal{E}^{[7]}$}
    & \makecell{$\mathcal{E}^{[8]}$}
    & \makecell{Model \\ complex.}
    \\ 
\hline
\\
\multicolumn{4}{l}{Global model}
& \multicolumn{8}{l}{Number of modes: 16}
\\
\hline
GLOR
    & -        
    & -        
    & -        
    & \makecell{52.1\% \\ $\pm$ 8.9\%}        
    & \makecell{50.8\% \\ $\pm$ 10.6\%}        
    & \makecell{47.1\% \\ $\pm$ 9.5\%}        
    & \makecell{69.7\% \\ $\pm$ 12.7\%}        
    & \makecell{52.7\% \\ $\pm$ 16.0\%}        
    & \makecell{57.0\% \\ $\pm$ 17.9\%}        
    & \makecell{62.6\% \\ $\pm$ 19.0\%}        
    & \makecell{59.8\% \\ $\pm$ 21.1\%}        
    & \makecell{82.1\% \\ $\pm$ 22.2\%}        
    & -        
    \\ [10pt]  
G1
    & 1        
    & 1        
    & -        
    & \makecell{62.1\% \\ $\pm$ 10.8\%}        
    & \makecell{60.5\% \\ $\pm$ 12.7\%}        
    & \makecell{62.4\% \\ $\pm$ 14.1\%}        
    & \makecell{74.1\% \\ $\pm$ 14.8\%}        
    & \makecell{57.1\% \\ $\pm$ 17.6\%}        
    & \makecell{66.9\% \\ $\pm$ 23.3\%}        
    & \makecell{75.2\% \\ $\pm$ 26.6\%}        
    & \makecell{72.9\% \\ $\pm$ 25.5\%}        
    & \makecell{89.1\% \\ $\pm$ 28.5\%}        
    & 272        
    \\ [10pt] 
G2
    & 1        
    & 2        
    & -        
    & \makecell{61.2\% \\ $\pm$ 10.8\%}        
    & \makecell{59.8\% \\ $\pm$ 12.8\%}        
    & \makecell{60.6\% \\ $\pm$ 14.1\%}        
    & \makecell{74.2\% \\ $\pm$ 14.7\%}        
    & \makecell{57.3\% \\ $\pm$ 17.9\%}        
    & \makecell{65.1\% \\ $\pm$ 23.1\%}        
    & \makecell{74.1\% \\ $\pm$ 25.5\%}        
    & \makecell{72.1\% \\ $\pm$ 26.0\%}        
    & \makecell{89.0\% \\ $\pm$ 27.4\%}        
    & 2448        
    \\ 
\hline
\hline
\multicolumn{2}{l}{Local model}
& \multicolumn{3}{r}{Number of modes for}
    & $\mathcal{D}_1$
    & $\mathcal{D}_2$
    & $\mathcal{D}_3$
    & $\mathcal{D}_4$
    & $\mathcal{D}_5$
    & $\mathcal{D}_6$
    & $\mathcal{D}_7$
    & $\mathcal{D}_8$
    &
\\                                  
\multicolumn{5}{r}{}
    & 11        
    & 9        
    & 5        
    & 2        
    & 1        
    & 1        
    & 1        
    & 1        
    \\ 
LLOR
    & -        
    & -        
    & -        
    & \makecell{53.4\% \\ $\pm$ 8.2\%}        
    & \makecell{50.3\% \\ $\pm$ 10.9\%}        
    & \makecell{47.3\% \\ $\pm$ 11.1\%}        
    & \makecell{71.1\% \\ $\pm$ 12.5\%}        
    & \makecell{63.1\% \\ $\pm$ 15.2\%}        
    & \makecell{79.5\% \\ $\pm$ 18.6\%}        
    & \makecell{78.2\% \\ $\pm$ 16.1\%}        
    & \makecell{74.5\% \\ $\pm$ 21.0\%}        
    & \makecell{73.0\% \\ $\pm$ 18.6\%}        
    & -        
    \\ [10pt]  
L1
    & 8        
    & 1        
    & -        
    & \makecell{66.7\% \\ $\pm$ 10.6\%}        
    & \makecell{62.6\% \\ $\pm$ 13.5\%}        
    & \makecell{64.2\% \\ $\pm$ 15.8\%}        
    & \makecell{77.8\% \\ $\pm$ 14.3\%}        
    & \makecell{70.2\% \\ $\pm$ 17.9\%}        
    & \makecell{95.8\% \\ $\pm$ 26.1\%}        
    & \makecell{98.0\% \\ $\pm$ 28.1\%}        
    & \makecell{95.2\% \\ $\pm$ 32.4\%}        
    & \makecell{94.0\% \\ $\pm$ 28.7\%}        
    & 266        
    \\ [10pt] 
L1-I
    & 8        
    & 1        
    & \checkmark        
    & \makecell{64.1\% \\ $\pm$ 10.1\%}        
    & \makecell{60.1\% \\ $\pm$ 12.1\%}        
    & \makecell{63.0\% \\ $\pm$ 14.5\%}        
    & \makecell{76.0\% \\ $\pm$ 13.7\%}        
    & \makecell{67.5\% \\ $\pm$ 16.8\%}        
    & \makecell{86.6\% \\ $\pm$ 24.3\%}        
    & \makecell{91.6\% \\ $\pm$ 25.9\%}        
    & \makecell{93.6\% \\ $\pm$ 32.0\%}        
    & \makecell{94.0\% \\ $\pm$ 28.7\%}        
    & 714        
    \\ [10pt] 
L2-I
    & 8        
    & 2        
    & \checkmark        
    & \makecell{63.6\% \\ $\pm$ 10.0\%}        
    & \makecell{59.5\% \\ $\pm$ 11.9\%}        
    & \makecell{62.2\% \\ $\pm$ 14.6\%}        
    & \makecell{75.9\% \\ $\pm$ 13.8\%}        
    & \makecell{67.5\% \\ $\pm$ 17.0\%}        
    & \makecell{86.7\% \\ $\pm$ 24.4\%}        
    & \makecell{91.9\% \\ $\pm$ 26.6\%}        
    & \makecell{93.8\% \\ $\pm$ 32.2\%}        
    & \makecell{94.0\% \\ $\pm$ 28.7\%}        
    & 1930        
    \\
\hline
\end{tabular}
}
\caption{
Summary of the prediction error and uncertainty range for the global $\mathcal{E}$ and local $\mathcal{E}^{[p]}$ models
over the testing dataset of the cavity flow.
The errors are averages over 100 initial conditions drawn from the testing dataset, integrated over the coherence time $T_c$.
}
    \label{Tab:Cavity_SummaryResults}
\end{table}

\begin{figure}[t!]
    \centering
    \includegraphics[width=0.85\linewidth]{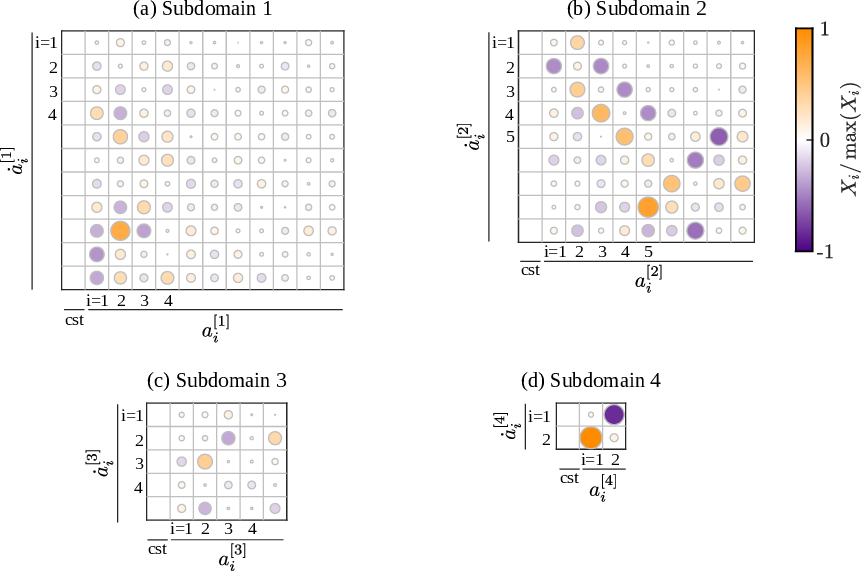}
    \caption{
    Distribution of coefficients for subdomains (a) $\mathcal{D}_1$, (b) $\mathcal{D}_2$, (c) $\mathcal{D}_3$, and (d) $\mathcal{D}_4$ of the cavity local model (L2-I).
    }
    \label{Fig:Cavity_Coefficients}
\end{figure}

Figure~\ref{Fig:Cavity_Coefficients} shows the coefficients associated with the linear terms in the L2-I compound model.
Interestingly, the leading modes in subdomain $\mathcal{D}_1$ interact mainly with high-order modes.
This may be related to the disappearance of small structures in the bottom right corner of the domain.
On the other hand, subdomain~$\mathcal{D}_2$ displays a complex interaction between modes that may be associated with the vortex shedding in the mixing layer.
For subdomain~$\mathcal{D}_3$, there is a strong coupling between modes 2 and 3, both including Rossiter at St=0.12 and 0.2.
This suggests acoustic feedback affects the upper and upstream parts of the flow through the second and third Rossiter modes.
Finally, coefficients of subdomain~$\mathcal{D}_4$ reveal that the flow just above the cavity can be modelled by a "simple" oscillator characterising the advection of large-scale structures.
Note that in addition to these coefficients, there is also the contributions of the quadratic and interaction terms.
However, for the sake of understanding the dominant dynamics in each subdomain, only the linear terms have been analysed.

\begin{figure}[t!]
    \centering
    \includegraphics[width=\linewidth]{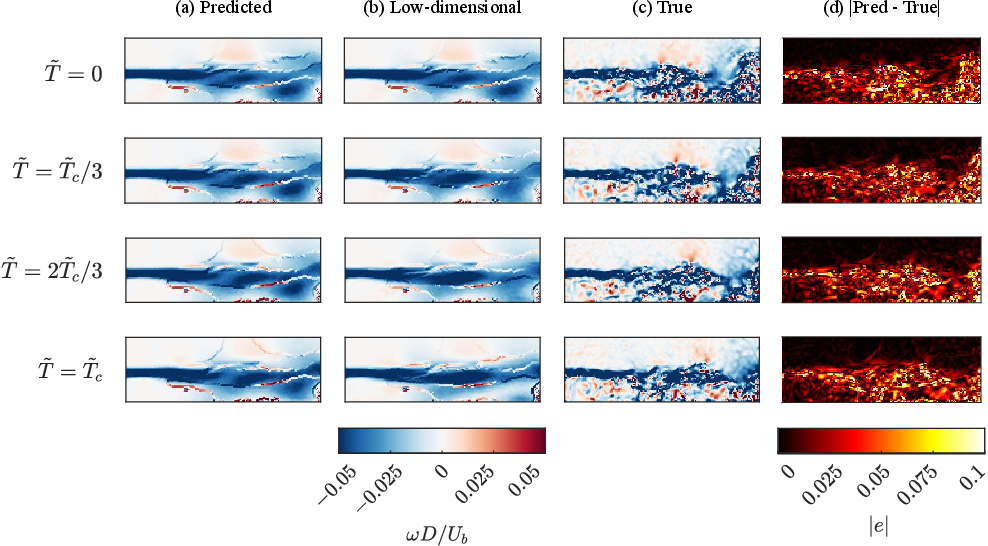}
    \caption{
    Vorticity fields for the cavity flow (a) predicted by the compound local modelling method,
    (b) reconstructed with a local low-order representation and (c) true data.
    (d) shows the difference between the predicted flow and the true flow field.
    The time units are given in convective units.
    The initial condition at $\tilde{T}=0$ is obtained from the same snapshot in the test data set.
    The initial snapshot is chosen so that the reconstruction error is similar to the median reconstruction error among 100 initial conditions.
    The low-order reconstruction is obtained with the same number of modes as the compound local model.
    }
    \label{Fig:Cavity_Fields}
\end{figure}
Figure~\ref{Fig:Cavity_Fields} shows the time evolution of the vorticity for the compound mode.
The model truncation eliminates the small structures of the flow.
As in the jet flow, the difference in energy reconstruction between each subdomain creates discontinuities in the flow field that are highlighted by the vorticity.
The compound model manages to reproduce the advection of the vortical structure above the cavity flow (red region), corresponding to domain $\mathcal{D}_4$,
as well as the advection of the central blue structure in the mixing layer ($\mathcal{D}_2$).
However, it fails to capture the disappearance of the blue structure in the bottom-right corner, thus increasing the local error.
This latter phenomenon may be due to three-dimensional effects that a two-dimensional model is not expected to reproduce.

In short, the proposed method achieves practically the same reconstruction error with a simpler model, and does so with an interaction network that ignores the dominant feedback mechanism of the flow.
The larger error of $\mathcal{D}_{8}$, which has no incoming edge in the network of figure~\ref{Fig:Cavity}(c) and is thus modelled by its self-interaction only, suggests that a data-driven identification of the couplings (\S~\ref{Sec:InteractionNetwork}) would be the first step to improve the model.

\section{Conclusions}\label{Sec:Conclusions}

This paper presents a data-driven methodology to derive compound local reduced-order models of complex fluid flows. The method rests on three core enablers: (1) the spatial decomposition of the flow domain into overlapping subdomains; (2) the definition of an interaction network that encodes the coupling structure between subdomains, and (3) the sequential integration of model coefficients using \ac{SINDy}~\citep{brunton2016discovering,brunton2016sparse}, guided by the identification of \acp{SCC} of the network.
Together, these ingredients yield a coupled system of local simpler models that capture both the internal dynamics of each subdomain and its interactions with neighbouring regions, while remaining parsimonious and physically interpretable.

The framework has been validated on three configurations of increasing complexity.
First, the fluidic pinball under steady open-loop periodic actuation,
i.e., where the two rear cylinders are rotating at incommensurable frequencies.
The flow domain is partitioned into nine subdomains based on kinematic proximity.
The identified model successfully reproduces the temporal coefficients of each subdomain by exploiting the inter-subdomain connectivity encoded in the interaction network.
For the experimental jet flow, reconstructed from two-dimensional time-resolved \ac{PIV} snapshots, the compound local model is shown to achieve superior predictive performance compared to global approaches of equivalent complexity.
Moreover, the spatial partitioning naturally facilitates the interpretation of the coherent structures present in each region and their mutual interactions, an advantage that global models inherently lack.

Finally, the method is demonstrated on a turbulent cavity flow at high Reynolds number. In this case, the partitioning isolates the mixing layer, the inner cavity flow and two regions of the outer flow locked to the second and third Rossiter modes, and the compound model matches the prediction error of the global model of the same order with 21\% fewer coefficients.

Several limitations of the present framework should be acknowledged.
The sequential regression strategy and the definition of subdomain interactions are tailored to advection-dominated flows in which information propagates in a preferred direction.
Extending the coupling formulation to flows with more intricate inter-subdomain interaction remains an open challenge.
Similarly, the method is not well suited to fully developed turbulence, where coherent structures are not ``attached'' to fixed spatial regions, and the notion of a stable subdomain loses physical meaning.
Yet, compound modelling shows benefits for moderately high Reynolds number flow as reported by the modelling of an experimental turbulent cavity flow (\S~\ref{Sec:TurbulentCavityFlow}).
For this case, in which the advection-based network cannot encode the upstream acoustic feedback of the Rossiter mechanism, the compound model still matches the prediction error of the global model. 
This indicates that the gain in parsimony is robust to the simplifications of the interaction prior, and that a data-driven identification of the couplings is the natural next step to extend the method to flows that are not advection-dominated.
Finally, the current demonstration of control in compound modelling involves the same open-loop forcing in training and testing, limiting the generalisability.
A first step towards unseen actuation commands is presented in Appendix~\ref{App:FP_NonPeriodicControl}, where a compound model trained with a symmetric chirp outperforms a global model in the prediction of the response to a desynchronised forcing for more than 100 convective time units.
Looking ahead, current efforts are directed towards extending the framework to flows under unsteady actuation and time-varying operating conditions, where the subdomain topology itself may evolve. Two additional strategies may be investigated: identifying deforming subdomains that can appear and disappear in response to changing flow conditions, and pooling data across multiple operating points to identify subdomains associated with specific unsteady dynamics. The low-dimensional nature of the resulting models makes them natural candidates for embedding within model predictive control frameworks. More broadly, the divide-and-conquer philosophy underpinning this work is expected to prove fruitful for modelling multi-body flow configurations,
where the interaction among several bodies gives rise to precisely the kind of multi-regime,
spatially structured dynamics
and opens the way to hybrid compound modelling where the global dynamics is described with a coupled system of local, fine-tuned models.

\section*{Acknowledgements}  
We appreciate fruitful discussions with L. Franceschelli, L. Marra, M. Raiola, A. Rodr\'{i}guez-Asensio and I. Tirelli.
Special thanks to Y. Zhang and L.~N. Cattafesta for sharing the experimental data on the turbulent cavity flow.
The Department of Aerospace Engineering at Universidad Carlos~III de Madrid has been accredited as Unit of Excellence ‘María de Maeztu’, a distinction awarded by the Spanish State Research Agency for the period 01/01/2026-31/12/2031.

\section*{Funding} 
This project has received funding from the European Research Council (ERC) under the European Union’s Horizon 2020 research and innovation program (grant agreement No 949085). Views and opinions expressed are, however, those of the authors only and do not necessarily reflect those of the European Union or the European Research Council. Neither the European Union nor the granting authority can be held responsible for them.

\section*{Declaration of interests} 
The authors report no conflict of interest.

\section*{Data availability statement} 
The dataset used in this work will be made fully available upon publication.
The methodology has been implemented in MATLAB and is openly available online on \href{https://github.com/QihongLH/ST-CCM-Code}{https://github.com/QihongLH/ST-CCM-Code}.
The code Space-Time Cluster Compound Modelling (ST-CCM) includes two modules:
Cluster-based Network Modelling (CNM) for the kinematical description of the flow \citep{LiHuQ2026manuscript} and Compound Local Modelling (CLM) for the dynamical prediction (present work).

\section*{Authors ORCIDs}

\noindent\includegraphics[scale=0.06]{orcid.pdf}
Guy Y. Cornejo Maceda
\href{https://orcid.org/0000-0001-7499-7569}{https://orcid.org/0000-0001-7499-7569}

\noindent\includegraphics[scale=0.06]{orcid.pdf}
Qihong L. Li-Hu
\href{https://orcid.org/0009-0008-5601-9970}{https://orcid.org/0009-0008-5601-9970}

\noindent\includegraphics[scale=0.06]{orcid.pdf}
Andrea Ianiro
\href{https://orcid.org/0000-0001-7342-4814}{https://orcid.org/0000-0001-7342-4814}

\noindent\includegraphics[scale=0.06]{orcid.pdf}
Stefano Discetti
\href{https://orcid.org/0000-0001-9025-1505}{https://orcid.org/0000-0001-9025-1505}

\appendix

\counterwithin{figure}{section}
\counterwithin{table}{section}

\section{Choice of the number of modes}\label{App:JetModeSelection}
This appendix details the error versus complexity balance for the global model and local model with two mode selection methods.
We recall that the number of modes for each subdomain directly affects the complexity of the model.
the two methods for selecting the number of modes are:
The pooled and the independent approach.
In the pooled selection method, employed in \S~\ref{Sec:Jet},
all the local modes are pooled together and ranked based on their energy.
The number of modes is then selected such that their cumulative sum reaches a given threshold (60\% in this case).
The benefit of this method is the focus on the most energetic regions of the flow.
The regions with larger velocity fluctuation shall be described by a larger number of modes
than regions with smoother dynamics.
The independent selection method consists of considering each subdomain independently
and selecting the number of modes accordingly, i.e., modes are selected until their cumulative sum reaches a threshold set as a percentage of the total energy of the subdomain.
This assures a higher reconstruction fidelity at the expense of a larger global model complexity.

\begin{table}
    \centering
    \begin{tabular}{ccccccc}
\makecell{Mode selection method}
    & $\mathcal{D}_1$
    & $\mathcal{D}_2$
    & $\mathcal{D}_3$
    & $\mathcal{D}_4$
    & $\mathcal{D}_5$
    & $\mathcal{D}_6$
\\
Pooled
    & 20        
    & 10        
    & 9        
    & 8        
    & 5        
    & 5        
\\
Independent
    & 12        
    & 12        
    & 12        
    & 12        
    & 9        
    & 8        
\end{tabular}
\caption{
Number of modes per subdomain for the reconstruction of 60\% of the jet flow fluctuating energy.
}
    \label{Tab:ModeNumber}
\end{table}
\begin{figure}[t!]
    \centering
    \includegraphics[width=0.5\linewidth]{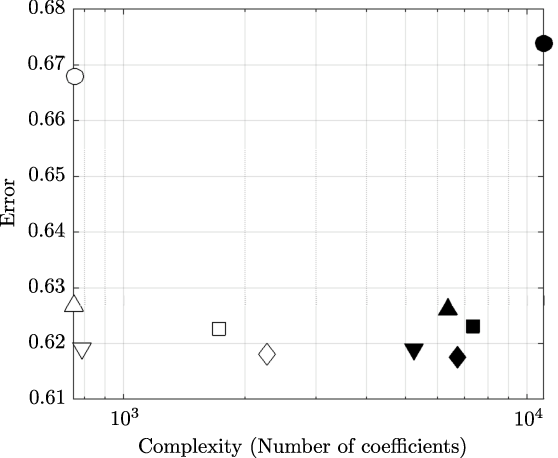}
    \caption{
    Complexity of the model versus prediction error for the global and compound local model.
    Complexity is measured as the number of parameters in the model of the jet flow.
    Constant-linear and constant-linear-quadratic models are depicted without and with filling, respectively.
    ($\circ$, $\bullet$) corresponds to the global models.
    ($\square$, $\blacksquare$) and ($\triangle$, $\blacktriangle$) correspond to models obtained via the pooled selection method,
    with and without interaction between subdomains, respectively.
    Similarly, ($\lozenge$, $\blacklozenge$) and ($\triangledown$, $\blacktriangledown$) correspond to models obtained via the independent selection method,
    with and without interaction between subdomains, respectively.
    }
    \label{Fig:JetComplexityError}
\end{figure}
Table~\ref{Tab:ModeNumber} summarises the number of modes per subdomain for the jet flow.
Expectedly, more modes are given to the largest subdomain ($\mathcal{D}_1$) for the pooled method.
The independent method leads to a more uniform distribution of modes for each subdomain, leading to submodels of similar complexity.
Figure~\ref{Fig:JetComplexityError} shows both mode selection methods and the global model for reference.
The number of modes for the global model is chosen so that the constant-linear model has a similar complexity to the constant-linear compound local model without interactions ($\triangle$).
Note that the constant-linear-quadratic compound local models obtained via the independent selection method ($\triangledown$, $\lozenge$, $\blacktriangledown$, $\blacklozenge$) have a lesser complexity than the ones obtained with the pooled selection method ($\triangle$, $\square$, $\blacktriangle$, $\blacksquare$).
This is due to the quadratic scaling of the number of modes.

\section{Local models for subdomains $\mathcal{D}_{2}$, $\mathcal{D}_{3}$, $\mathcal{D}_5$, and $\mathcal{D}_6$ of the jet flow}
\label{App:JetAnalyseSubdomains}
This appendix details the coefficient matrix and modes of the subdomains located downstream of the jet flow.
\begin{figure}[t!]
    \centering
\includegraphics[width=0.9\linewidth]{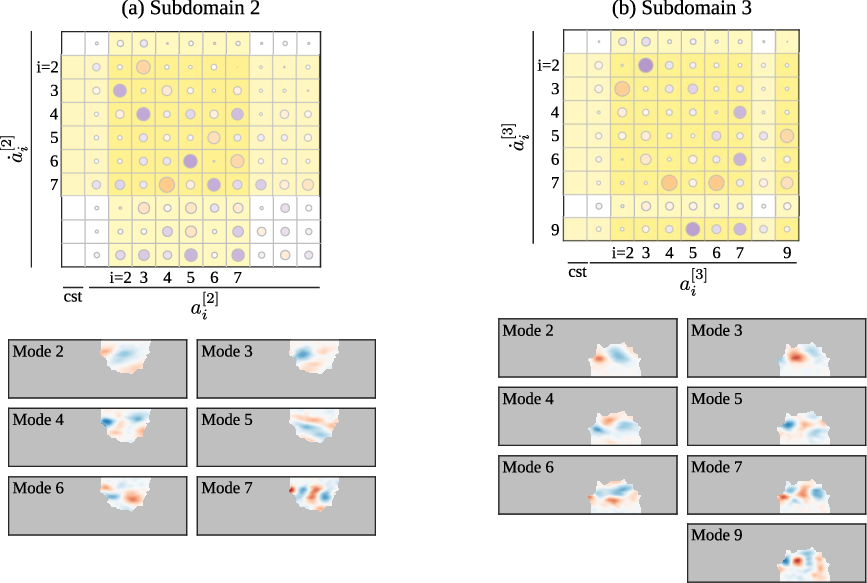}
    \caption{
        Distribution of the intrinsic linear coefficients for subdomains $\mathcal{D}_{2}$ and $\mathcal{D}_{3}$ of the jet flow local model (L1-I) and vorticity fields for the modes associated with the largest coefficients.
    Only the significant matrices of coefficients are displayed.
    The colourmaps are the same as in figure~\ref{Fig:JetTR_Coeff_S1}.    }
    \label{Fig:JetTR_Coeff_S3-4}
\end{figure}
Figure~\ref{Fig:JetTR_Coeff_S3-4} gives the coefficients of the linear operator of subdomains $\mathcal{D}_{2}$ and $\mathcal{D}_{3}$.
Both matrices display negative coefficients on the diagonal, indicating a decay of the modes for those subdomains.
Interestingly, the matrices share similarities in the coupling of pairs of modes.
Modes 2 and 3 for both subdomains seem to describe the advection of a vortex.
Similarly, modes 5 and 9 of subdomain $\mathcal{D}_{3}$ seem to depict the advection of a vortex.
The rest of the modes do not have a clear interpretation, suggesting complex nonlinear dynamics.

\begin{figure}[t!]
    \centering
    \includegraphics[width=0.9\linewidth]{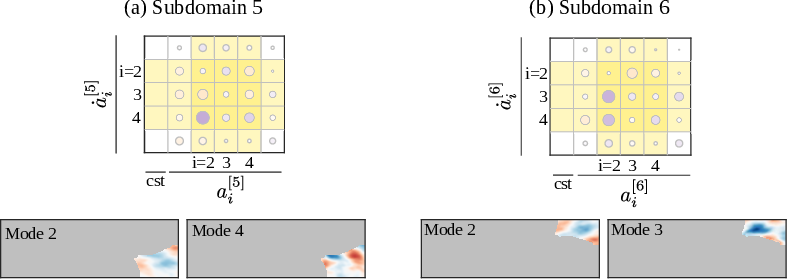}
    \caption{
        Distribution of the intrinsic linear coefficients for subdomains $\mathcal{D}_5$ and $\mathcal{D}_6$ of the jet flow local model (L1-I) and vorticity fields for the modes associated with the largest coefficients.
    Only the significant matrices of coefficients are displayed.
    The colourmaps are the same as in Figure~\ref{Fig:JetTR_Coeff_S1}.
        }
    \label{Fig:JetTR_Coeff_S5-6}
\end{figure}
Figure~\ref{Fig:JetTR_Coeff_S5-6} shows that for subdomains $\mathcal{D}_5$ and $\mathcal{D}_6$,
the diagonal terms are also negative.
This corroborates the disappearance of the structures due to mixing.
For each subdomain, one mode pair stands out, describing the advection of a vortical structure.

\section{Fluidic pinball under non-periodic control}
\label{App:FP_NonPeriodicControl}
In this appendix, we demonstrate the benefits of compound local modelling for flows under non-periodic actuation, in particular when distinct forcings are applied simultaneously in different regions of the flow.
The model is trained with a symmetric actuation and tested with an asymmetric one, i.e. with actuation commands that are not seen during training.
The test case is the fluidic pinball introduced in \S~\ref{Sec:FluidicPinball}.

\subsection{Data generation}

\begin{figure}[t!]
    \centering
    \includegraphics[width=0.8\linewidth]{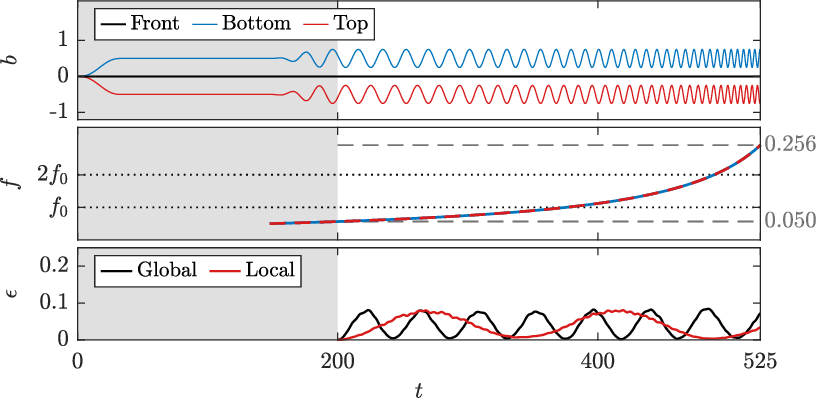}
    \caption{
        Training data for the fluidic pinball under non-periodic control.
        Top: actuation commands of the front ($b_F$, black), bottom ($b_B$, blue) and top ($b_T$, red) cylinders.
        Middle: instantaneous forcing frequency of the rear cylinders.
        Bottom: prediction error $\epsilon$ of the global (black) and compound local (red) models.
        The grey area indicates the buffer time, which is not used for modelling.
        }
    \label{Fig:FP_Train}
\end{figure}

\begin{figure}[t!]
    \centering
    \includegraphics[width=0.8\linewidth]{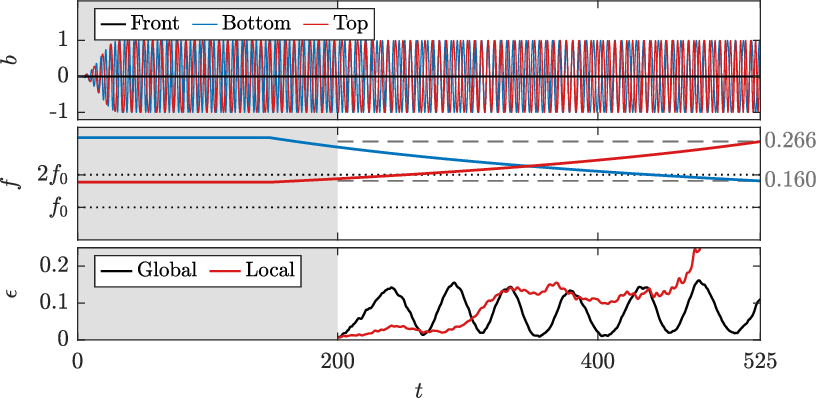}
    \caption{
        Testing data for the fluidic pinball under non-periodic control.
        Top: actuation commands of the front ($b_F$, black), bottom ($b_B$, blue) and top ($b_T$, red) cylinders.
        Middle: instantaneous forcing frequency of the bottom (blue) and top (red) cylinders.
        Bottom: prediction error $\epsilon$ of the global (black) and compound local (red) models.
        The grey area indicates the buffer time, which is not used for testing.
        }
    \label{Fig:FP_Test}
\end{figure}

Two data sets are generated, one for training and one for testing, with the same configuration and Reynolds number ($\mathit{Re} = 30$) as in \S~\ref{Sec:FluidicPinball}.
Both simulations start from the post-transient unforced flow and are sampled every $\Delta t = 0.1$.
The actuation command $b$ of one cylinder is its circumferential velocity, normalised by $U_\infty$ and positive for counter-clockwise rotation.
The front cylinder does not rotate ($b_F = 0$) in either data set.
For training, the rear cylinders counter-rotate symmetrically, following a chirp superimposed on a constant boat-tailing command $b_0$ (figure~\ref{Fig:FP_Train}).
The command $b_0$ is first reached with a smooth ramp without oscillations over $3T_0 \approx 34$, where $T_0 = 1/f_0$.
It is then held constant for $10 T_0 \approx 114$, so that the flow adapts to the steady boat tailing.
The chirp starts at $t_c = 13 T_0 \approx 148$, and the commands read
\begin{equation}
    b_B(t) = -b_T(t) = b_0 + A \sin\left( 2\pi \int_{t_c}^{t} f(\tau) \, \mathrm{d}\tau \right),
    \qquad
    \frac{1}{f(t)} = \frac{1}{f_1} - \gamma \, (t - t_c),
    \label{Eq:FP_TrainCommand}
\end{equation}
with $b_0 = 0.5$, $A = 0.25$, $f_1 = f_0/2 = 0.044$ and $\gamma = 0.05$.
The forcing period decreases linearly in time, so that the frequency increases by about 5\% per cycle and reaches $f_2 = 3.5 f_0 = 0.308$ after 39 cycles.
The amplitude is tapered with a raised cosine over the first and last two cycles of the chirp; both tapers lie outside the modelling window.
The commands remain between 0.25 and 0.75, below the boat-tailing command that suppresses vortex shedding.
In this configuration, steady boat tailing reduces the amplitude of the lift coefficient from about 0.21 for $b_0 = 0$ to 0.090 for $b_0 = 0.75$, and suppresses vortex shedding for $b \approx 0.95$.
For testing, the bottom and top cylinders are desynchronised: the frequency of the top cylinder increases while that of the bottom cylinder decreases (figure~\ref{Fig:FP_Test}).
The commands read
\begin{subequations}
\begin{eqnarray}
    b_T(t) = \cos\left( 2\pi \int_{0}^{t} f_T(\tau) \, \mathrm{d}\tau \right),
    & \qquad &
    \frac{1}{f_T(t)} = \frac{1}{f_{c1}} + \Delta P \, s(t),
    \label{Eq:FP_TestCommandTop}\\
    b_B(t) = \cos\left( 2\pi \int_{0}^{t} f_B(\tau) \, \mathrm{d}\tau \right),
    & \qquad &
    \frac{1}{f_B(t)} = \frac{1}{f_{c2}} - \Delta P \, s(t),
    \label{Eq:FP_TestCommandBottom}
\end{eqnarray}
\label{Eq:FP_TestCommand}
\end{subequations}

\noindent where $f_{c1} = \sqrt{\pi} f_0$ and $f_{c2} = \pi f_0$ are the forcing frequencies of \S~\ref{Sec:FluidicPinball}, $\Delta P = 1/f_{c2} - 1/f_{c1}$, and $s(t)$ increases linearly from 0 at $t = t_c$ to 1 at $t = t_c + T_s$, with $T_s = 35 T_0.$
The commands are multiplied by the same smooth ramp from 0 to 1 over the first $3T_0$.
Until $t = t_c$, the forcing is thus the one of \S~\ref{Sec:FluidicPinball}.
Then, the periods of the two cylinders vary linearly in time in opposite directions, until the two frequencies are swapped.
Within the testing window, $f_T$ increases from 0.165 to 0.266 and $f_B$ decreases from 0.251 to 0.160.
The two frequencies are equal at $t \approx 347$.

In both data sets, the first 200 convective time units are discarded as a buffer.
The following 325 time units, $t \in [200, 525]$ (3251 snapshots), are used for modelling and testing, respectively.
In the following, $\tilde{T} = t - 200$ denotes the time elapsed since the beginning of this window.

In short, the model is learned from a symmetric actuation and tested on an asymmetric one.
The testing commands differ from the training ones not only in their symmetry, but also in their mean value (zero instead of $\pm b_0$), their amplitude (1 instead of 0.25) and their frequency content (two simultaneous frequencies instead of one).
The testing frequencies remain within the range covered by the training data, except for the top cylinder at the end of the window ($t > 505$), where $f_T$ slightly exceeds 0.256.

\subsection{Model structure}

\begin{figure}[t!]
    \centering
    \includegraphics[width=0.8\linewidth]{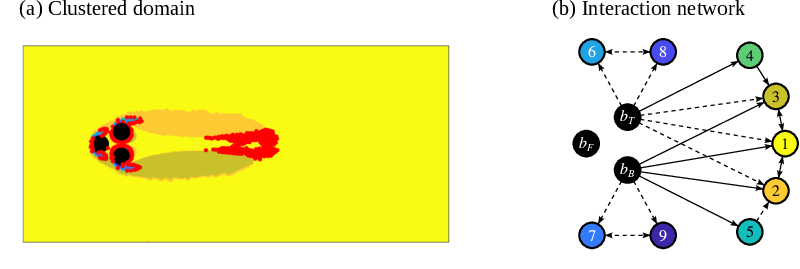}
    \caption{
        Flow field partitioning for the fluidic pinball under non-periodic control (training data).
        (a) Overlapping subdomains obtained with fuzzy $k$-means++.
        The overlapping regions are depicted in red.
        (b) Directed graph of the interaction network for the obtained partitioning.
        Control is indicated by black vertices.
        A solid arrow means that this influence is effectively identified in the model, while a dashed arrow means that the model coefficients linking the two subdomains are zero.
        }
    \label{Fig:FP_Train_Partitioned}
\end{figure}
The domain is partitioned with the same parameters as in \S~\ref{Sec:FluidicPinball}, i.e. a fuzzy $k$-means++ clustering of the ISOMAP coordinates of the vorticity field with $m = 2$ and $\mu = 0.4$, applied to the training data.
This results in nine subdomains, depicted in figure~\ref{Fig:FP_Train_Partitioned}(a).
The partitioning is symmetric as expected by the symmetric forcing.
The symmetric regions differ only by the sign of the vorticity.
As in \S~\ref{Sec:FluidicPinball}, the number of modes per subdomain is selected with the pooled approach so that 99\% of the fluctuating energy is reconstructed.
This yields 13 modes for $\mathcal{D}_{1}$,
4 modes for $\mathcal{D}_{2}$ and $\mathcal{D}_{3}$,
1 mode for $\mathcal{D}_{4}$ and $\mathcal{D}_{5}$,
and no mode for the remaining four subdomains,
which are thus reduced to their mean flow.
The compound model therefore contains 23 variables, whereas the global POD requires 12 modes to reconstruct the same energy.

The interaction network is depicted in figure~\ref{Fig:FP_Train_Partitioned}(b), which shows that the interaction network is symmetrical, as in the domain partitioning.
Note that subdomains $\mathcal{D}_2$ and $\mathcal{D}_3$ are swapped compared to the partitioned domain.
Both subdomains are influenced by the top and bottom cylinders.
This is explained by small regions (mainly covered in red in the figure) downstream of the top and bottom cylinders that belong to $\mathcal{D}_3$ and $\mathcal{D}_{2}$, respectively.
Moreover, a closer inspection shows that these regions share exactly one point with these cylinders.
Hence, $\mathcal{D}_2$ and $\mathcal{D}_3$ are both influenced by the two rear cylinders.

As in \S~\ref{Sec:FluidicPinball}, a constant-linear model is selected for its simplicity.
The specificity of this test case is the addition of bilinear terms combining the actuation command and the flow features.
These terms account for the multiplicative effect of the actuation on the flow dynamics.
Indeed, the rotation of the rear cylinders modifies the base flow and, thus, the growth rate of the shedding modes, as illustrated above by the progressive suppression of vortex shedding with boat tailing.
Such terms arise naturally in Galerkin models when the actuation enters through the boundary conditions, from the projection of the convective term~\citep{noack2011galerkin}.
The resulting model structure is
\begin{subequations}
\begin{eqnarray}
    \dot{\bm{a}}^{[p]} &=& \bm{c}_0^{[p]} + L^{[p]} \> \bm{a}^{[p]}
        \label{Eq:FPNP_Self}\\
    & & + \sum_{q \in \mathcal{N}(p)} \tilde{L}^{[p,q]} \> \bm{a}^{[q]}
        \label{Eq:FPNP_Interaction}\\
    & & + L_b^{[p]} \> [\bm{b}, \> \dot{\bm{b}}]^{T}
        \label{Eq:FPNP_Control}\\
    & & + L_{ba}^{[p]} \> (\bm{b} \otimes \bm{a}^{[p]}),
        \label{Eq:FPNP_Bilinear}
\end{eqnarray}
\label{Eq:FPModelStructureNonPeriodic}
\end{subequations}

\noindent where $\bm{b}$ gathers the commands of the cylinders that share points with subdomain $\mathcal{D}_p$, $\otimes$ denotes the Kronecker product, so that $\bm{b} \otimes \bm{a}^{[p]}$ contains all the products $b_i a_j^{[p]}$, and $L_{ba}^{[p]}$ is the matrix of bilinear coefficients.
The other terms are defined as in \S~\ref{Sec:FluidicPinball}.
The global model has the same structure, without the interaction term (\ref{Eq:FPNP_Interaction}).
Both models are identified following the procedure of \S~\ref{Sec:FluidicPinball}, and integrated from the snapshot at $t = 200$ of each data set over 325 time units.

\subsection{Results}
Figures~\ref{Fig:FP_Train} and \ref{Fig:FP_Test} (bottom) display the prediction error $\epsilon$ of the global and compound local models for the training and testing data, respectively, where
$$\epsilon(t) = \cfrac{\| \hat{\bm{u}}(t) - \bm{u}(t) \|^2}{\| \bm{u}(t) \|^2}.$$

\begin{figure}[t!]
    \centering
    \includegraphics[width = \textwidth]{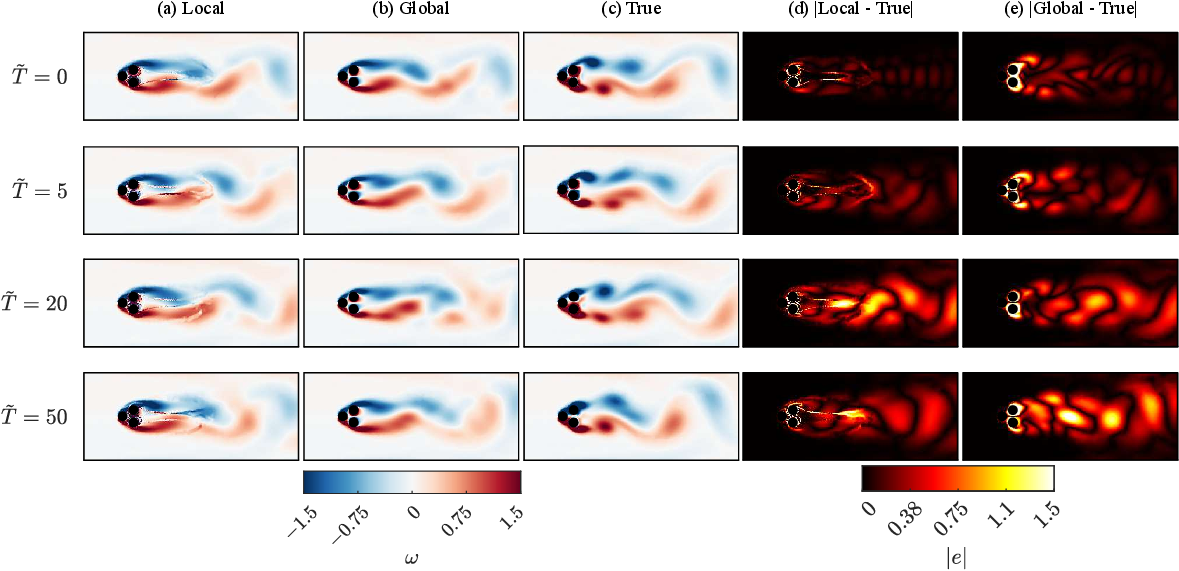}
    \caption{
        Vorticity fields for the fluidic pinball under the testing actuation (a) predicted by the compound local model, (b) predicted by the global model, (c) true data, (d) error between the compound local model and the true data, and (e) error between the global model and the true data.
        at $\tilde{T} = 0$, 5, 20, and 50.
        The initial condition at $\tilde{T} = 0$ is the snapshot at $t = 200$ of the testing data.
        We recall that $\tilde{T}$ stands for the nondimensionalized time.
        }
    \label{Fig:FP_Test_Fields}
\end{figure}

For the training data, the global and compound local models perform similarly.
For the testing data, the compound local model outperforms the global model: its error remains below 5\% for more than 100 time units.
This difference is expected from the design of the experiment.
During training, $b_T = -b_B$, so a global model cannot distinguish the individual contributions of the two rear cylinders: the corresponding regressors are collinear, and any distribution of the control coefficients between $b_B$ and $b_T$ fits the training data equally well.
This explains the asymmetry in the effective influence (solid black lines in the network) identified in the interaction network.
This asymmetry may be corrected with a training data set that separates the upper and lower dynamics.
Once the two cylinders are desynchronised, these distributions are no longer equivalent, and a global model is not expected to reproduce two distinct forcing frequencies.
This illustrates the main benefit of compound local modelling: localised dynamics are separated, modelled independently and integrated into a global representation.
As expected, the compound model eventually diverges, as it cannot capture the complex dynamics arising where the two forcing frequencies cross ($f_T = f_B$ at $t \approx 347$, i.e. $\tilde{T} \approx 147$).
The global model, on the other hand, mainly reproduces the slow variations of the mean flow and misses the oscillations.

Figure~\ref{Fig:FP_Test_Fields} shows that both models achieve the same level of reconstruction error close to the cylinders, with marginal improvements for the compound model.
The limited performance of the compound model for the near-field is expected, as the effective interaction between cylinders and subdomains is not properly identified, as we have seen in the interaction network.
The main benefit of the compound model is its ability to separate the near- and far-field, thus being able to model the latter more accurately,
while the global model fails to capture the evolution of the dynamics.
Interestingly, the boat-tailing component of the training actuation is key to the performance of the compound model.
Indeed, a compound model trained with the same chirp without boat tailing ($b_0 = 0$) performs similarly to the global model during the first 250 time units and then diverges.
A possible explanation is that boat tailing partially stabilises the flow and weakens the vortex shedding in the far wake.
The fluctuating energy is then less dominated by the far-wake dynamics, so that a larger share of it, and thus of the modes, is allocated to the subdomains adjacent to the actuated cylinders, where the response to each actuator can be modelled locally.
The chosen training actuation thus acts as a means to generate data in which the far-field dynamics do not dominate the whole field.
The relative intensity of the local and global dynamics appears to be another limitation of the method, which deserves further investigation.
Nonetheless, these results show that compound modelling can separate local dynamics and reproduce them independently.


\bibliographystyle{unsrtnat}
\bibliography{references}  
\end{document}